\documentclass[aps,prapplied,twocolumn,floatfix,nofootinbib,superscriptaddress,10pt]{revtex4-2}
\usepackage{amsmath,amssymb,graphicx,booktabs}
\usepackage{epstopdf}
\usepackage{amsfonts}
\usepackage{mathtools}
\usepackage{bigints}
\usepackage{xcolor}
\usepackage{braket}
\usepackage[normalem]{ulem}
\usepackage[T1]{fontenc}
\usepackage[colorlinks=true,allcolors=blue]{hyperref}
\newcommand{\um}{\,\mu\mathrm{m}}

\newcommand{\nm}{\,\mathrm{nm}}
\newcommand{\el}{\varepsilon_\ell}
\newcommand{\es}{\varepsilon_s}
\newcommand{\eo}{\varepsilon_0}
\newcommand{\dd}{\mathrm{d}}

\usepackage{textcomp,xcolor}
\definecolor{figorange}{HTML}{F47230}
\newcommand{\kbox}{{\setlength{\fboxsep}{1.2pt}\fcolorbox{figorange}{white}{$\kappa^2$}}}
\usepackage{tikz}
\usetikzlibrary{arrows.meta}

\begin{document}

\title{Surface participation of superconducting circuits from two capacitance calculations}

\author{Joseph Yaker}
\email[Corresponding author: ]{joey.yaker@gmail.com}
\address{Northwestern University, Evanston, Illinois 60208, USA}
\author{Nicolas Dirnegger}
\address{Department of Electrical and Computer Engineering, UCLA, Los Angeles, CA, USA}

\begin{abstract}
The contribution of a thin dielectric layer to loss in a superconducting circuit is proportional to its surface participation, the fraction of electric energy stored in the layer. Direct evaluation typically requires resolving nanometer-scale features in millimeter-scale circuits. We instead infer surface participation from the sensitivity of capacitance to small displacements of the metal edges. This sensitivity and the electric energy stored near the edges depend on the same integral of the squared edge-field amplitude. We obtain the sensitivity from two capacitance calculations by expanding and contracting the metal pattern by about \(1\,\mu\mathrm{m}\). The one remaining length, an inner cutoff set by the edge profile, is calibrated once for each interface and fabrication process. For six complete qubit layouts, the predicted metal--substrate participations agree with boundary-element calculations to within 4\%. Together, the two finite-element calculations take about a minute. A learned capacitance model reduces this time to about a second, with participation estimates within 10\% of boundary-element values for six rectangular-pad layouts. The same sensitivity predicts frequency shifts due to over-etching, allowing layouts of equal capacitance to be compared in terms of surface participation and etch tolerance.
\end{abstract}

\maketitle

\section{Introduction}
Two-level defects in nanometer-thick dielectric layers at the
metal--substrate (MS), substrate--air (SA) and metal--air (MA)
interfaces can limit the relaxation time $T_1$ of superconducting
qubits~\cite{gao2008,muller2019,wang2015,crowley2023}.
A dielectric layer $i$ contributes $p_i\tan\delta_i$ to the
inverse quality factor $1/Q=1/(\omega T_1)$, where $\tan\delta_i$ is its loss
tangent. The surface participation $p_i$ is the fraction of the total electric energy
stored in that layer. Surface participation is therefore widely used to compare qubit geometries and estimate dielectric loss~\cite{gambetta2017,ganjam2024}.

Direct calculation of $p_i$ in a millimeter-scale circuit
requires resolving the electric field in dielectric layers
only a few nanometers thick, with particularly fine
resolution near the metal edges, where the field diverges
in the ideal-sheet limit.
Existing approaches combine coarse three-dimensional
solutions with finely resolved two-dimensional
cross-sections~\cite{wang2015}, employ conformal
maps~\cite{murray2018,martinis2022}, extrapolate across
successively refined meshes~\cite{lunin2025}, or use
specialized boundary-integral
solvers~\cite{sesq2026,nist2026}.
Many layouts can satisfy the same capacitance and coupling requirements yet differ substantially in surface participation. Evaluating each candidate directly can make layout optimization computationally expensive.

By comparison, capacitance can be calculated with
micrometer-scale mesh elements using standard electrostatic
solvers, and capacitances for complete qubit layouts are
also available from databases and learned
models~\cite{squadds2024,qcap2026}.
Estimating surface participation from these calculations
would allow dielectric loss to be evaluated alongside
other circuit parameters during design.

At a fixed voltage, capacitance determines the total electric energy stored in a circuit but reveals little about how much of that energy resides near material interfaces. We show that the sensitivity of capacitance to small displacements of the metal edges provides this information.

Let $b$ denote a uniform outward displacement of the metal
pattern in the plane of the substrate, with the edges
facing the junction gap held fixed. The resulting
change in capacitance [Eq.~(\ref{eq:dcdb})] and the
energy stored in a thin dielectric layer near the edges [Eq.~(\ref{eq:edgelayer})] depend on the
integral of the squared edge-field amplitude. Eliminating the common integral yields an estimate
of the surface participation,
\begin{equation}
p=KX\ln\frac{R}{r_0},\qquad
X=\frac{\partial\ln C}{\partial b},\qquad
K=\frac{t}{\pi}\,
\frac{\varepsilon_\mathrm{eff}}{\eo+\es},
\label{eq:rule}
\end{equation}
where $X$ is the capacitance sensitivity, $C$ is the
capacitance of the qubit mode, $t$ and
$\el$ are the thickness and permittivity of the dielectric
layer, $\es$ is the substrate permittivity, and
$\varepsilon_\mathrm{eff}$ is given in
Eq.~(\ref{eq:edgelayer}).

\begin{figure*}
\definecolor{figblue}{HTML}{257DE0}\definecolor{figsoft}{HTML}{666666}\definecolor{figink}{HTML}{191919}
\begin{tikzpicture}[font=\footnotesize, >={Stealth[length=4.5pt]},
  box/.style={draw=figink, line width=0.8pt, rounded corners=4pt, align=center, inner sep=5pt},
  add/.style={box, draw=figblue, dash pattern=on 3pt off 1.5pt},
  flow/.style={->, line width=0.7pt, figink},
  addflow/.style={->, line width=0.7pt, figblue, dash pattern=on 3pt off 1.5pt}]
\node[box, minimum width=2.6cm, minimum height=1.9cm] (lay) at (1.3,3.9) {\textbf{\small Layout}\\[5pt] the metal pattern};
\node[box, minimum width=4.8cm, minimum height=2.3cm] (ext) at (6.2,3.9) {\textbf{\small Capacitance extraction}\\[4pt] any tool: finite elements (Palace),\\ Q3D, boundary elements,\\ a database or a learned model\\ (SQuADDS, QCap)};
\node[box, minimum width=3.0cm, minimum height=1.9cm] (cir) at (11.1,3.9) {\textbf{\small Circuit model}\\[5pt] $f$, $\alpha$, couplings};
\draw[flow] (lay) -- (ext);
\draw[flow] (ext) -- (cir);
\draw[flow] (cir.north) to[out=160, in=20, looseness=0.6] node[above, text=figsoft] {adjust the layout} (lay.north);
\node[anchor=north west, align=left, text=figsoft, font=\footnotesize\itshape] at (0,2.4) {the design loop\\ already in use};
\node[add, minimum width=4.8cm, minimum height=1.95cm] (one) at (6.2,0.95) {\textbf{\small\color{figblue} Added: two more runs}\\[4pt] the same extraction, every edge\\ offset by $\pm b$ (junction gap kept)\\ $\Rightarrow\ X=\ln(C_+/C_-)/2b$};
\node[add, minimum width=8.1cm, minimum height=1.95cm] (loss) at (13.55,0.95) {\textbf{\small\color{figblue} Surface loss and etch tolerance}\\[4pt] $p=KX\ln(R/r_0)$ under the metal and on the substrate\\ $1/T_1\ni\omega p\tan\delta$;\enspace rank layouts;\enspace $\delta f/f=\tfrac12 X\delta$\\ a coarse eigenmode mesh: $p_h+KX\ln(\beta h/r_0)$};
\draw[addflow] (ext) -- (one);
\draw[addflow] (one) -- (loss);
\draw[addflow] (loss.north) to[bend right=20] node[right=3pt, text=figblue] {into the design} (cir.south east);
\node[anchor=north east, align=right, text=figsoft] at (17.6,4.6) {$r_0$: once per interface\\ and process, from one\\ known structure};
\end{tikzpicture}
\caption{Incorporating surface participation into the
circuit-design workflow. Solid lines indicate the existing
design steps. Dashed lines indicate two additional
capacitance calculations with the metal edges displaced
by $+b$ and $-b$. The resulting capacitance sensitivity
provides estimates of surface participation and etch
tolerance, as well as a correction to coarse-mesh
eigenmode simulations. The inner cutoff $r_0$ is
calibrated once per interface and fabrication process.}
\label{fig:fit}
\end{figure*}
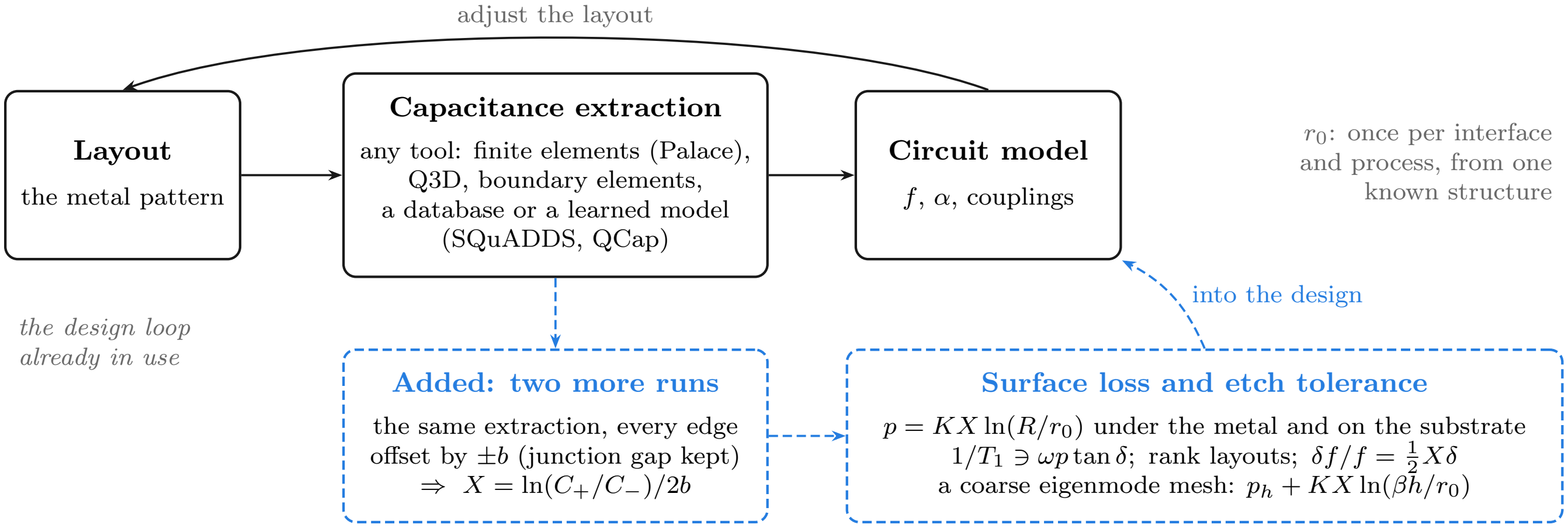

We calculate the capacitances $C_+$ and $C_-$ of two
layouts obtained by expanding and contracting the metal
pattern by the same distance $b$. The capacitance
sensitivity is then given by the central difference
\begin{equation}\label{eq:central_difference}
X\simeq\frac{\ln(C_+/C_-)}{2b}.
\end{equation}
Relative numerical errors common to both calculations
cancel in the capacitance ratio (Sec.~\ref{sec:runs}).
For geometries in which the gaps and conductor widths
differ by no more than a factor of ten, the geometric
outer cutoff can be estimated as $R\approx0.6/X$
(Sec.~\ref{sec:lengths}). In contrast, the inner cutoff
$r_0$ depends on the microscopic edge profile and is
calibrated once per interface and fabrication process.
At the MA interface, this calibration also accounts for
the contribution of the film sidewalls.
Figure~\ref{fig:fit} places the two calculations in the
circuit-design workflow.

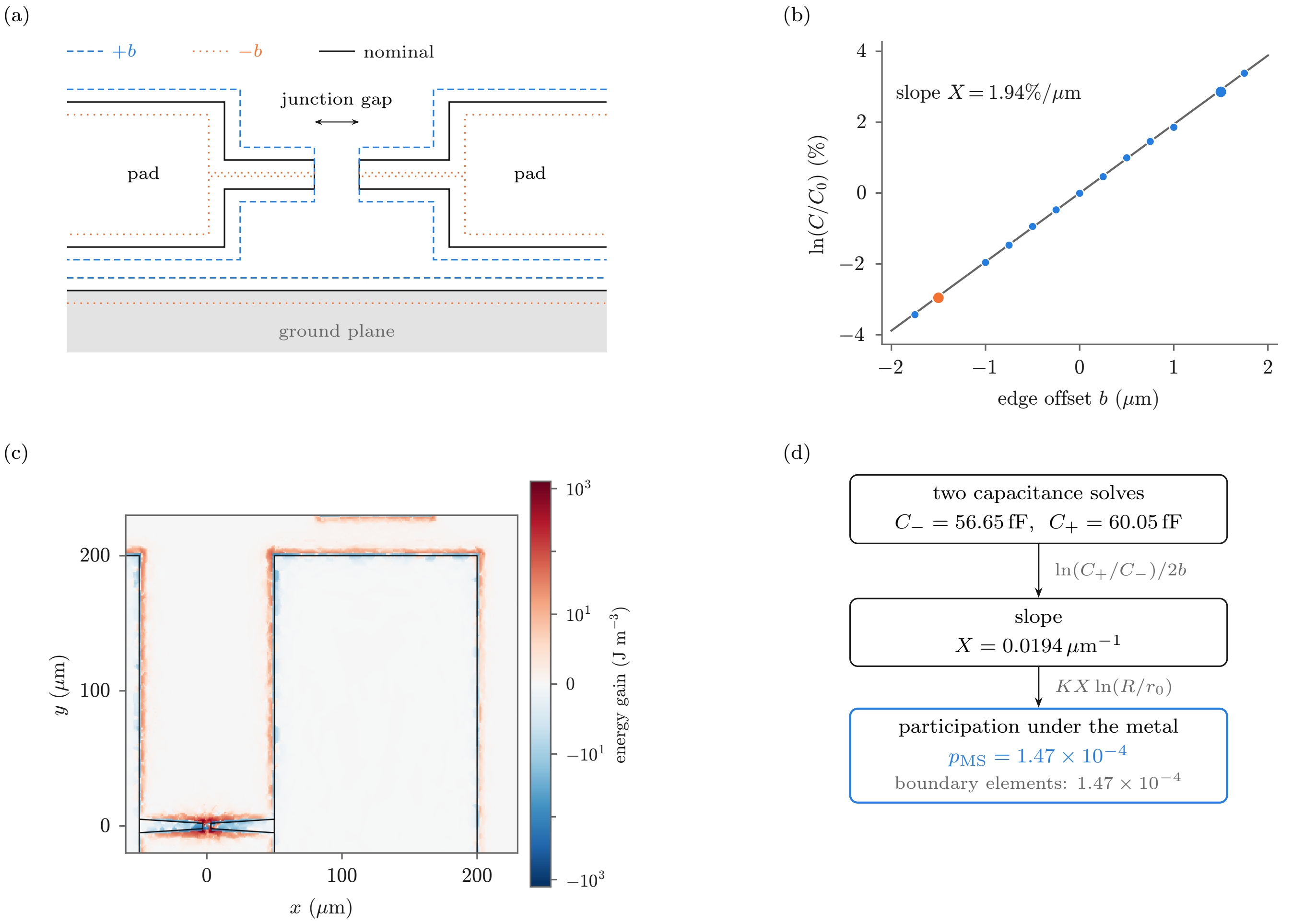
\begin{figure*}
\begin{minipage}[t]{0.52\textwidth}
{\raggedright\footnotesize (a)\par}
\vspace{3pt}
\centering
\definecolor{figblue}{HTML}{257DE0}\definecolor{figorange}{HTML}{F47230}\definecolor{figsoft}{HTML}{666666}\definecolor{figink}{HTML}{191919}\definecolor{figground}{HTML}{E3E3E3}
\begin{tikzpicture}[x=0.62cm, y=0.5cm, font=\scriptsize, >={Stealth[length=3pt]}]
\def\b{0.35}
\fill[figground] (-0.5,-3.9) rectangle (11.5,-2.2);
\draw[figink, line width=0.6pt] (-0.5,-2.2) -- (11.5,-2.2);
\draw[figblue, line width=0.6pt, dash pattern=on 2.5pt off 1.5pt] (-0.5,-2.2+\b) -- (11.5,-2.2+\b);
\draw[figorange, line width=0.6pt, dotted] (-0.5,-2.2-\b) -- (11.5,-2.2-\b);
\draw[figink, line width=0.6pt] (-0.5,3) -- (3,3) -- (3,1.4) -- (5,1.4) -- (5,0.6) -- (3,0.6) -- (3,-1) -- (-0.5,-1);
\draw[figink, line width=0.6pt] (11.5,3) -- (8,3) -- (8,1.4) -- (6,1.4) -- (6,0.6) -- (8,0.6) -- (8,-1) -- (11.5,-1);
\draw[figblue, line width=0.6pt, dash pattern=on 2.5pt off 1.5pt] (-0.5,3+\b) -- (3+\b,3+\b) -- (3+\b,1.4+\b) -- (5,1.4+\b) -- (5,0.6-\b) -- (3+\b,0.6-\b) -- (3+\b,-1-\b) -- (-0.5,-1-\b);
\draw[figblue, line width=0.6pt, dash pattern=on 2.5pt off 1.5pt] (11.5,3+\b) -- (8-\b,3+\b) -- (8-\b,1.4+\b) -- (6,1.4+\b) -- (6,0.6-\b) -- (8-\b,0.6-\b) -- (8-\b,-1-\b) -- (11.5,-1-\b);
\draw[figorange, line width=0.6pt, dotted] (-0.5,3-\b) -- (3-\b,3-\b) -- (3-\b,1.4-\b) -- (5,1.4-\b) -- (5,0.6+\b) -- (3-\b,0.6+\b) -- (3-\b,-1+\b) -- (-0.5,-1+\b);
\draw[figorange, line width=0.6pt, dotted] (11.5,3-\b) -- (8+\b,3-\b) -- (8+\b,1.4-\b) -- (6,1.4-\b) -- (6,0.6+\b) -- (8+\b,0.6+\b) -- (8+\b,-1+\b) -- (11.5,-1+\b);
\node at (1.2,1) {pad};
\node at (9.8,1) {pad};
\node at (5.5,3.05) {junction gap};
\draw[<->, figink, line width=0.4pt] (5,2.45) -- (6,2.45);
\node[text=figsoft] at (5.5,-3.35) {ground plane};
\draw[figblue, line width=0.6pt, dash pattern=on 2.5pt off 1.5pt] (-0.5,4.4) -- (0.3,4.4) node[right, text=figblue] {$+b$};
\draw[figorange, line width=0.6pt, dotted] (2.3,4.4) -- (3.1,4.4) node[right, text=figorange] {$-b$};
\draw[figink, line width=0.6pt] (5.1,4.4) -- (5.9,4.4) node[right] {nominal};
\end{tikzpicture}
\end{minipage}\hfill
\begin{minipage}[t]{0.4\textwidth}
{\raggedright\footnotesize (b)\par}
\vspace{3pt}
\centering
\includegraphics{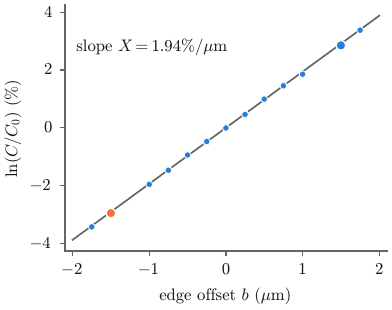}
\end{minipage}\\[10pt]
\begin{minipage}[t]{0.52\textwidth}
{\raggedright\footnotesize (c)\par}
\vspace{3pt}
\centering
\includegraphics{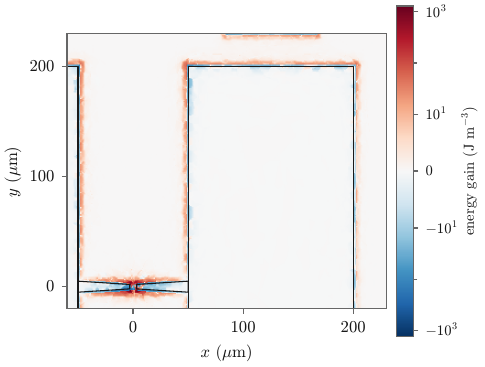}
\end{minipage}\hfill
\begin{minipage}[t]{0.4\textwidth}
{\raggedright\footnotesize (d)\par}
\vspace{3pt}
\centering
\definecolor{figblue}{HTML}{257DE0}\definecolor{figsoft}{HTML}{666666}\definecolor{figink}{HTML}{191919}
\begin{tikzpicture}[font=\footnotesize, >={Stealth[length=4pt]},
  stepbox/.style={draw=figink, line width=0.6pt, rounded corners=3pt, align=center, inner sep=4pt, minimum width=5.2cm},
  resultbox/.style={stepbox, draw=figblue, line width=0.8pt},
  lab/.style={text=figsoft, font=\scriptsize, right=3pt}]
\node[stepbox] (c) at (0,3.4) {two capacitance solves\\[2pt] $C_-=56.65$\,fF,\ \ $C_+=60.05$\,fF};
\node[stepbox] (x) at (0,1.7) {slope\\[2pt] $X=0.0194\,\mu\mathrm{m}^{-1}$};
\node[resultbox] (p) at (0,0) {participation under the metal\\[2pt] ${\color{figblue}p_\mathrm{MS}=1.47\times10^{-4}}$\\[1pt] {\color{figsoft}\scriptsize boundary elements: $1.47\times10^{-4}$}};
\draw[->, figink, line width=0.6pt] (c) -- node[lab] {$\ln(C_+/C_-)/2b$} (x);
\draw[->, figink, line width=0.6pt] (x) -- node[lab] {$KX\ln(R/r_0)$} (p);
\end{tikzpicture}
\end{minipage}
\caption{Estimating surface participation from two
capacitance calculations for a transmon with one
neighboring qubit.
(a) Expanded (dashed) and contracted (dotted) metal
patterns. The displacement $b$ is exaggerated for clarity.
The facing ends of the junction leads remain fixed.
(b) Dependence of $\ln C$ on the edge displacement $b$.
The slope gives the capacitance sensitivity $X$. Large
markers indicate the two calculations at $b=\pm1.5\um$.
(c) Change in electric energy density $0.25\um$ below
the metal following an outward displacement of $1.5\um$.
Regions of increased (red) and decreased (blue) energy
density lie predominantly near the metal edges, where
the surface layers store most of their electric energy
[Eqs.~(\ref{eq:edgelayer}) and~(\ref{eq:dcdb})].
(d) Calculation of the MS participation from the two
capacitances. An independent boundary-element calculation
gives $p_\mathrm{MS}=1.47\times10^{-4}$.}
\label{fig:steps}
\end{figure*}

For the transmon with one neighboring qubit shown in
Fig.~\ref{fig:steps}, displacements of $\pm1.5\um$
yield $C_+=60.05$\,fF and $C_-=56.65$\,fF.
These values give $X=0.0194\um^{-1}$ and an estimated
outer cutoff of $R=31\um$. A $3\nm$ MS layer with
$\el=10\,\eo$ on silicon ($\es=11.45\,\eo$) has
$K=1.01\times10^{-3}\um$. With $r_0=16.5\nm$
(Sec.~\ref{sec:cells}), the predicted participation is
$p_\mathrm{MS}=1.47\times10^{-4}$, within 1\% of
an independent boundary-element calculation.
The two capacitance calculations take about a minute
with a finite-element solver~\cite{palace} or about a
second with a learned capacitance model~\cite{qcap2026}.

With $R$ computed from the gap and conductor width,
Eq.~(\ref{eq:rule}) reproduces the exact participations
of coplanar lines investigated here to within 1\% (Sec.~\ref{sec:lengths}).
For capacitor pads and transmon geometries, the predicted
MS participations agree with independent numerical
reference calculations to within about 2\% and 6\%,
respectively. For the six complete qubit layouts,
agreement with the boundary-element reference is within
4\% (Secs.~\ref{sec:shapes} and~\ref{sec:cells}).

Differences in capacitance sensitivity can thus guide
layout optimization at fixed capacitance. Increasing the
separation between the transmon pads from 20 to $100\um$,
for example, lowers the predicted MS participation by
one-third and makes the qubit frequency less sensitive to
over- or under-etching
(Fig.~\ref{fig:trend}). We also use the capacitance
sensitivity to correct participation estimates from
coarse-mesh eigenmode simulations (Sec.~\ref{sec:mesh}).

\section{Theory}

We first relate the energy stored in a thin dielectric layer
to the change in capacitance when the conducting surface
beneath it is displaced. Extending the argument to the edges
of thin metal films then yields Eq.~(\ref{eq:rule}).

\subsection{Displacement of a conducting surface}

Consider a conducting surface coated with a thin
dielectric layer of thickness $t$ and permittivity
$\el$. At the conducting surface, the normal component of the
electric displacement equals the surface charge density
$\sigma$ and remains approximately constant across the
layer. With this approximation, the electric energy
stored in the layer is
\begin{equation}
U=\frac{t}{2\el}\int\sigma^2\,\dd A .
\label{eq:layer}
\end{equation}
Suppose a portion $S$ of the conducting surface is
displaced outward by $\delta b$ into a medium of
permittivity $\varepsilon_a$. At fixed voltage $V$,
the electric energy $\tfrac12CV^2$ increases by
$\sigma^2/(2\varepsilon_a)$ per unit volume swept out
by the displacement. Eliminating $\int_S\sigma^2\,\dd A$ from
Eq.~(\ref{eq:layer}) using this relation and normalizing
by $\tfrac12CV^2$ gives the surface participation
of the layer on $S$,
\begin{equation}
p_S=\frac{\varepsilon_a}{\el}\;t\;\frac{\partial\ln C}{\partial b_S},
\label{eq:face}
\end{equation}
which is the relation obtained for coated
waveguides~\cite{unger1957} and the dielectric
counterpart of Wheeler's incremental-inductance
rule~\cite{wheeler1942}.

For a system of several conductors, $C$ is the
capacitance of the qubit mode: the effective capacitance
seen by the junction, obtained by minimizing the electric
energy over the potentials of the floating conductors.
A fixed junction capacitance contributes to $C$ but
leaves $\partial C/\partial b$ unchanged.

For thin metal films, however, applying
Eq.~(\ref{eq:face}) is nearly as demanding as calculating
the participation directly. Charge is concentrated near
the edges, and displacing the film faces still requires
resolving the film thickness $T\approx0.1\um$ across a
millimeter-scale circuit. Displacing the edges in the
substrate plane instead avoids this requirement.

\subsection{Displacement of a metal edge}

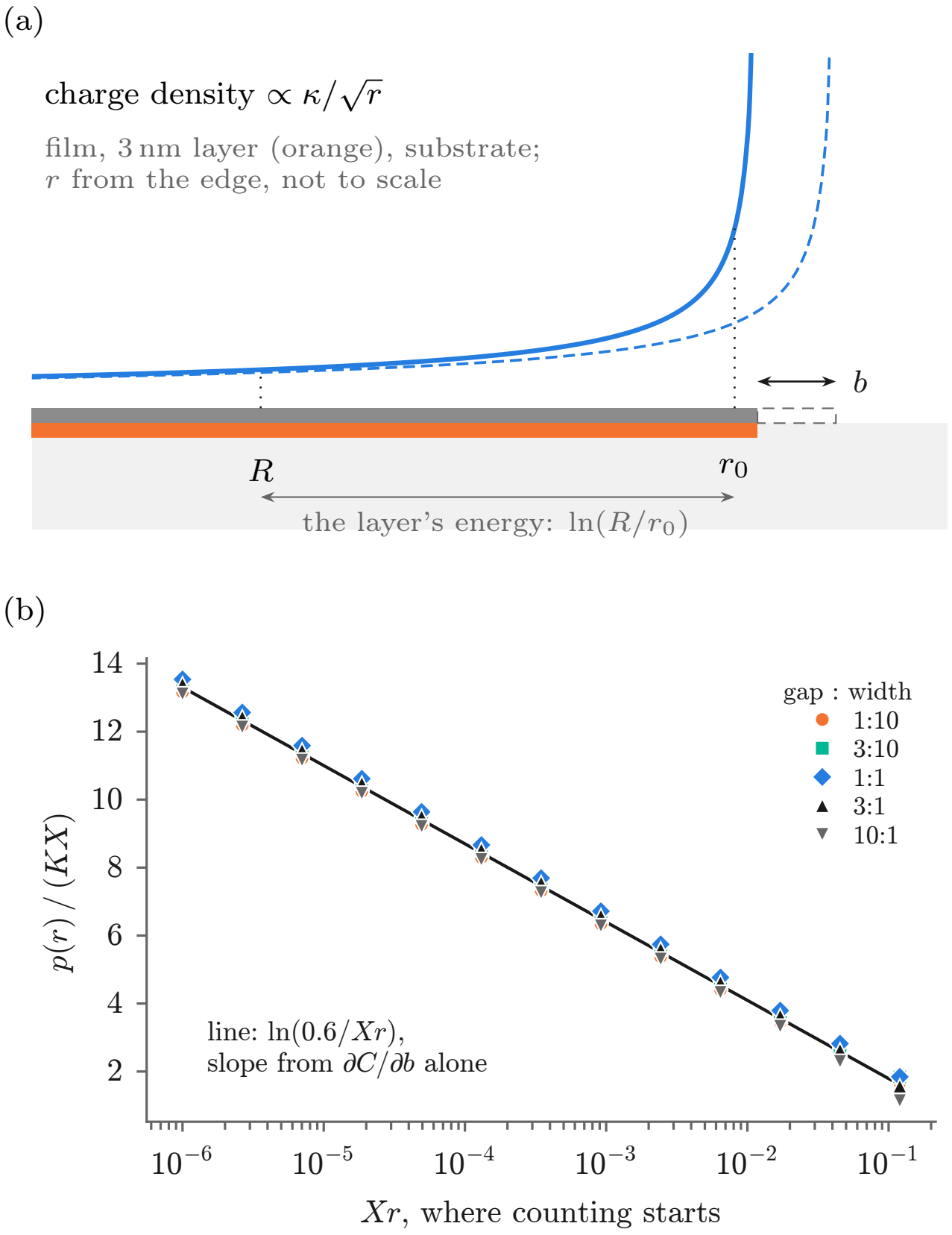
\begin{figure}
{\raggedright\footnotesize (a)\par}\vspace{3pt}
{\centering\definecolor{figblue}{HTML}{257DE0}\definecolor{figorange}{HTML}{F47230}\definecolor{figsoft}{HTML}{666666}\definecolor{figink}{HTML}{191919}
\definecolor{figfilm}{HTML}{8C8C8C}\definecolor{figsub}{HTML}{F1F1F1}
\begin{tikzpicture}[x=0.58cm, y=0.82cm, font=\footnotesize, >={Stealth[length=3.5pt]}]
\fill[figsub] (-10,-1.15) rectangle (4,-0.16);
\fill[figsub] (1.1,-0.16) rectangle (4,0);
\fill[figorange] (-10,-0.16) rectangle (1.1,0);
\fill[figfilm] (-10,0) rectangle (1.1,0.16);
\draw[figsoft, line width=0.4pt, densely dashed] (1.1,0) rectangle (2.3,0.16);
\begin{scope}
\clip (-10,-1.15) rectangle (4,4);
\draw[figblue, line width=1.2pt, domain=0.05:11.1, samples=160, smooth, variable=\t] plot ({1.1-\t},{0.16+1.15/sqrt(\t)});
\draw[figblue, line width=0.7pt, dash pattern=on 3pt off 1.5pt, domain=0.05:12.3, samples=160, smooth, variable=\t] plot ({2.3-\t},{0.16+1.15/sqrt(\t)});
\end{scope}
\draw[<->, figink, line width=0.5pt] (1.1,0.45) -- (2.3,0.45) node[right=1pt] {$b$};
\draw[figink, dotted, line width=0.5pt] (0.75,0.16) -- (0.75,{0.16+1.15/sqrt(0.35)});
\draw[figink, dotted, line width=0.5pt] (-6.5,0.16) -- (-6.5,{0.16+1.15/sqrt(7.6)});
\node[below] at (0.75,-0.25) {$r_0$};
\node[below] at (-6.5,-0.25) {$R$};
\draw[<->, figsoft, line width=0.4pt] (-6.5,-0.8) -- (0.75,-0.8);
\node[below, text=figsoft, font=\scriptsize] at (-2.9,-0.8) {the layer's energy: $\ln(R/r_0)$};
\node[anchor=west] at (-10,3.55) {charge density $\propto\kappa/\sqrt r$};
\node[anchor=north west, align=left, text=figsoft, font=\scriptsize] at (-10,3.25) {film, 3\,nm layer (orange), substrate;\\ $r$ from the edge, not to scale};
\end{tikzpicture}\par}\vspace{8pt}
{\raggedright\footnotesize (b)\par}\vspace{3pt}
{\centering\includegraphics{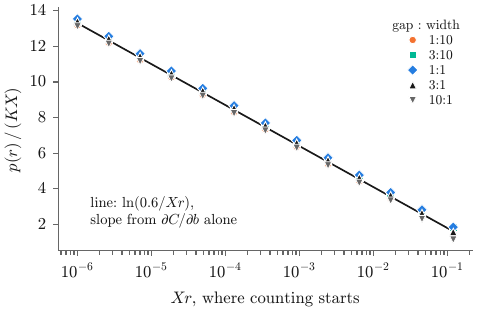}\par}
\caption{Relationship between the edge field and
surface participation.
(a) Schematic, not to scale. The surface charge density
near a metal edge
varies as $\kappa/\sqrt{r}$. Displacing the edge by
$b$ shifts the charge distribution. The energy stored
in a thin surface layer depends logarithmically on
the ratio of the outer cutoff $R$ to the inner
cutoff $r_0$.
(b) Surface participation of a thin layer under or on
the metal of a coplanar line (MS or MA, which coincide
after normalization), integrated beyond a
distance $r$ from each edge and normalized by $KX$.
The participation and capacitance sensitivity are
obtained from the exact electric field and
capacitance, respectively. For gap-to-width ratios
from 1:10 to 10:1, the normalized participations follow
$\ln[0.6/(Xr)]$. The logarithmic slope agrees with
the predicted value to within one part in $10^4$
over ratios from 1:100 to 100:1.}
\label{fig:why}
\end{figure}

Consider the edge of an infinitesimally thin conducting
sheet [Fig.~\ref{fig:why}(a)], with polar coordinates
$(r,\theta)$ centered on the edge and the metal at
$\theta=\pm\pi$. Near the edge, the potential and electric
field magnitude are
\begin{equation}
\psi=\kappa\sqrt{r}\cos(\theta/2), \quad |E|=\frac{\kappa}{2\sqrt{r}}.
\end{equation}
Symmetry of the local solution about $\theta=0$, where
the substrate is exposed, ensures that its form is
unchanged by the substrate. Dependence on the circuit
geometry enters through the amplitude $\kappa(s)$, with
$s$ the arc length along the metal edge.

On the two faces of the sheet, the field is normal, and
the surface charge densities at the MS and MA interfaces
have magnitudes $\es|E|$ and $\eo|E|$, respectively.
Along the exposed substrate, the field is tangential and
therefore continuous across the SA layer. Integrating the
electric energy density from the inner cutoff $r_0$ to
the outer cutoff $R$ gives the energy stored in the layer
per unit length of edge,
\begin{equation}
\frac{\dd U}{\dd s}=\frac{t\,\varepsilon_\mathrm{eff}}{8}\,\kbox\,\ln\frac{R}{r_0},\quad
\varepsilon_\mathrm{eff}=\begin{cases}\es^2/\el&\text{MS}\\ \eo^2/\el&\text{MA}\\ \el&\text{SA.}\end{cases}
\label{eq:edgelayer}
\end{equation}
With $|E|\propto1/\sqrt{r}$, the electric energy density
varies as $1/r$, and the logarithmic dependence reflects
the equal contributions to $\dd U/\dd s$ from each
decade of distance between $r_0$ and $R$.

To calculate the change in capacitance, we advance the
metal edge by a distance $\delta$ and measure $x$ from the
original edge along the direction of displacement. Before
the displacement, the potential on the newly covered
strip, relative to the conductor, has magnitude
$\kappa\sqrt{x}$. After the displacement, the charge
density on the strip, summed over the two faces of the
sheet, has magnitude $(\eo+\es)\kappa/(2\sqrt{\delta-x})$.
Following Irwin's crack-closure
argument~\cite{irwin1957}, we obtain the change in
electric energy per unit length of edge by integrating
half the product of this potential and charge density
over the strip $0<x<\delta$. Using
\begin{equation}
    \int_0^\delta\sqrt{\frac{x}{\delta-x}}\,\dd x =\frac{\pi\delta}{2}
\end{equation}
and integrating along the displaced edges gives
\begin{equation}
\frac{\partial C}{\partial b}=\frac{\pi}{4}\,\frac{\eo+\es}{V^2}\oint\kbox\,\dd s ,
\label{eq:dcdb}
\end{equation}
consistent with the shape derivative obtained for flat
conductors in a uniform medium~\cite{muratov2022}.

Equations~(\ref{eq:edgelayer}) and~(\ref{eq:dcdb})
share the same dependence on the squared edge-field
amplitude $\kappa^2$. We can therefore obtain
$\oint\kappa^2\,\dd s$ from the capacitance derivative
$\partial C/\partial b$ without resolving the field
near the edges. For a common outer cutoff $R$, integrating
Eq.~(\ref{eq:edgelayer}) along the edges and normalizing by
the total electric energy $\tfrac12CV^2$ gives the surface
participation. Eliminating $\oint\kappa^2\,\dd s$ using
Eq.~(\ref{eq:dcdb}) then yields Eq.~(\ref{eq:rule}).
Figure~\ref{fig:why}(b) tests Eq.~(\ref{eq:rule}) on
coplanar lines, whose electric field and capacitance are
known analytically.

In a general layout, each edge $e$ has its own outer
cutoff $R_e$ and contributes $X_e$ to the total
capacitance sensitivity. Summing over edges with a common
inner cutoff $r_0$ gives
\begin{equation}
p=K\sum_e X_e\ln\frac{R_e}{r_0}.
\end{equation}
A single effective outer cutoff $R$, the weighted geometric
mean of the $R_e$, reproduces this sum exactly
(Appendix~\ref{app:outer-length}); the approximation enters
only when $R$ is estimated, for example as $0.6/X$.

\subsection{Outer and inner cutoff lengths}
\label{sec:lengths}

The outer cutoff $R$ is the geometric length over which
the $\sqrt{r}$ dependence of the potential holds. For a
conducting disk, $RX=1/2$; for coplanar lines whose gap
and conductor width differ by no more than a factor of
ten, $RX$ ranges from about 0.5 to 0.75. Taking $RX\approx0.6$ from this range
(Appendix~\ref{app:outer-length}) gives $R\approx0.6/X$,
an estimate that requires only the capacitance
sensitivity and reproduces the exact participations of
these lines to within 3\%. When the gap $g$ and
conductor width $w$ of a coplanar line are known, setting
$R=gw/\sqrt{g^2+w^2}$ in Eq.~(\ref{eq:rule}) brings the
predictions within 1\% of the exact values for
gap-to-width ratios from 1:100 to 100:1. Because $R$
enters logarithmically, a factor-of-two error in $R$
changes the predicted participation by about 10\% for
the layouts considered here. The quoted relative errors apply to the range of absolute dimensions investigated here, with $r_0=16.5\,\mathrm{nm}$. For a fixed gap-to-width ratio, the relative error also depends on the absolute geometric scale through $\ln(R_{\mathrm{eff}}/r_0)$, as shown in Eq.~(B6).

The inner cutoff $r_0$ marks where the idealized
$\sqrt{r}$ dependence of the potential breaks down near
the physical metal edge. For an infinitesimally
thin sheet, integrating the unperturbed field through
the dielectric layer gives $r_0=t/(2e)$, or
$t/(\sqrt{2}\,e)$ when only the normal field component
is included. At a fabricated metal edge, $r_0$ follows
from a two-dimensional calculation of the edge profile or
from a calibration on a structure of known participation.
Conductor-loss calculations determine a stopping distance
at metal edges in the same way~\cite{lewin1984,holloway1994}.

Table~\ref{tab:c} lists the process constants
$c=\ln(1\um/r_0)$ obtained from two-dimensional
calculations of the edge profiles considered here.
Averaging $c$ over the two faces of a film of thickness
$T$ without a substrate gives $r_0=T/290.4$, within 0.2\%
of Lewin's result $T/(4\pi e^\pi)=T/290.8$~\cite{lewin1984}.
For films on silicon and sapphire, we exclude the region
within $3\nm$, one layer thickness, of each corner. There
the field varies as $r^{-0.475}$, so the layer energy
converges only as $r^{0.05}$, and within a layer thickness
the thin-layer picture fails.

For the edge profiles considered here, the film sidewalls account for 40--50\% of the
MA participation. Since
an infinitesimally thin sheet has no sidewalls, their
contribution is absorbed into the calibrated $r_0$.
When applied to other edge profiles computed in the same
way, the calibrated value predicts the MA participation
with errors of $-10$ to $+15\%$.

\begin{table}
\caption{Dimensionless process constants
$c=\ln(1\um/r_0)$ obtained from two-dimensional
finite-element calculations~\cite{schoberl1997}.
These constants enter Eq.~(\ref{eq:rule}) through
$\ln(R/r_0)=c+\ln(R/1\um)$.
The metal films have thickness $T$ and square edges.
The dielectric layers are $3\nm$ thick with
$\el=10\,\eo$. The substrate permittivities are
$11.7\,\eo$ for silicon (room temperature; the
three-dimensional calculations use the low-temperature
value $11.45\,\eo$) and $10.5\,\eo$ for sapphire. In the
trench rows, the silicon is etched $0.1\um$ deep beside
the metal. In the row without a substrate, MS denotes the
lower face of the film and SA the plane of that face
outside the metal.}

\label{tab:c}
\begin{ruledtabular}
\begin{tabular}{lccc}
 & MS & SA & MA \\ \hline
No substrate, $T=0.2\um$ & 4.15 & 4.83 & 10.4 \\
Silicon, $T=0.1\um$ & 5.23 & 5.62 & 12.2 \\
Silicon, $T=0.2\um$ & 5.31 & 5.50 & 13.3 \\
Sapphire, $T=0.2\um$ & 5.25 & 5.47 & 13.1 \\
Silicon, $T=0.1\um$, trench $0.1\um$ & 4.04 & 5.26 & 10.4 \\
Silicon, $T=0.2\um$, trench $0.1\um$ & 3.97 & 5.18 & 11.0 \\
\end{tabular}
\end{ruledtabular}
\end{table}

\begin{figure*}
\includegraphics{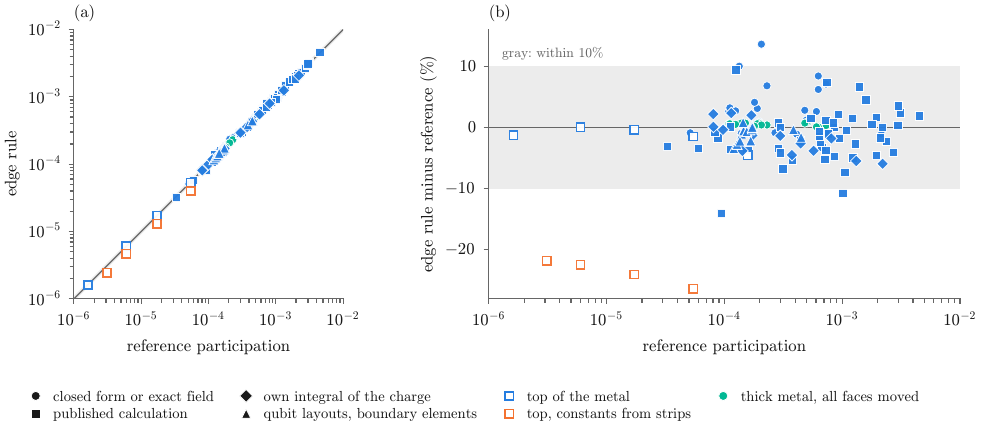}
\caption{Comparison of Eq.~(\ref{eq:rule}) with
reference calculations based on direct integration
of the electric field or surface charge density.
Each of the 135 comparisons corresponds to one
structure and one dielectric interface.
(a) Predicted participation against the reference
value.
(b) Relative difference between the two calculations.
The shaded region indicates agreement within 10\%.
Marker shapes give the reference method: circles,
closed forms or exact fields; squares, published
calculations; diamonds, our direct integrals of the
surface charge; triangles, boundary-element calculations.
Filled blue markers represent the MS and SA
interfaces, except for 20 circles that represent all metal faces of thick strips in a uniform medium, evaluated with Eq.~(\ref{eq:rule}) plus the cover contribution where a grounded cover is present. Green markers represent thick metal films evaluated by displacing each conductor face
[Eq.~(\ref{eq:face})]. Open markers represent the
MA interface of the lines of Ref.~\cite{acharya2026},
calibrated on the $60\um$ line of the same set (blue) or
with constants from our own strip calculations (orange).
With the strip constants, Eq.~(\ref{eq:rule})
underestimates the MA participation by 22 to 26\%.}
\label{fig:checks}
\end{figure*}

\begin{figure*}
\includegraphics{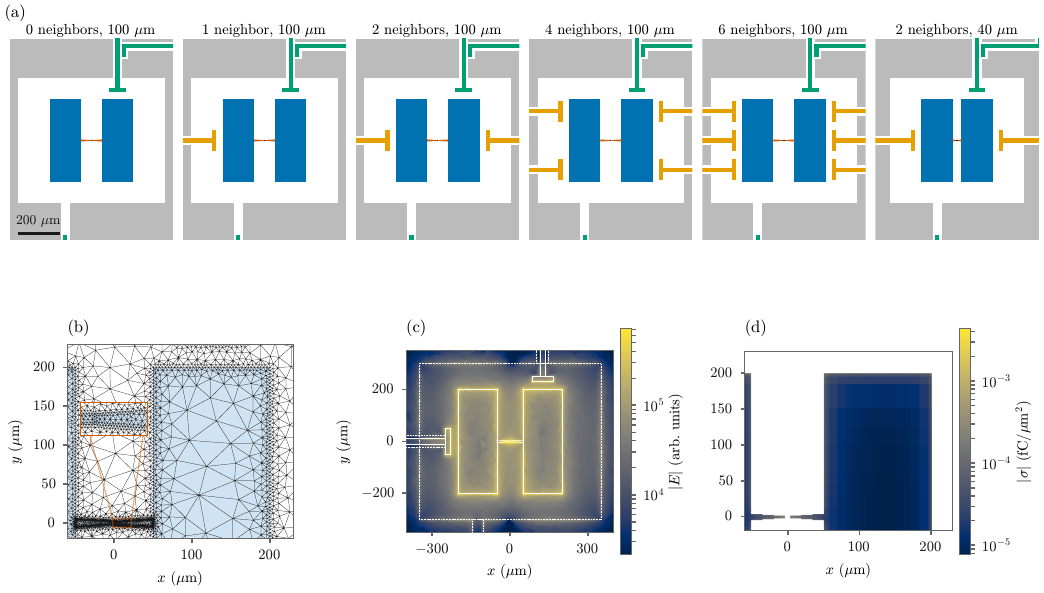}
\caption{Complete qubit layouts and numerical
field calculations.
(a) The six layouts showing the main capacitor
pads (blue), coupling pads (orange), readout and
drive structures (green), and tapered junction
leads (red) within the ground-plane opening
(gray).
(b) Eigenmode mesh (Sec.~\ref{sec:mesh}) near a junction
lead for the layout with one neighboring qubit. The element
size is $4\um$ along the metal edges and $1\um$
near the leads (inset).
(c) Electric field magnitude $|E|$ of the qubit
mode $0.25\um$ below the metal, in arbitrary units.
(d) Surface charge density obtained from the
boundary-element calculation for the region shown
in (b). Both (c) and (d) use logarithmic scales.}
\label{fig:systems}
\end{figure*}

\subsection{Grounded covers and geometric constraints}

A grounded cover introduces an additional length scale through its height $H$
above the metal pattern. Setting $\varepsilon_a=\eo$ in
Eq.~(\ref{eq:face}) gives the participation of a
dielectric layer on the cover,
$(t\,\eo/\el)|\partial\ln C/\partial H|$. Where the field
between a pad and the cover is approximately uniform, an
identical layer on the upper face of the pad has a
comparable participation, which we add to the MA
participation from Eq.~(\ref{eq:rule}). For the MS
interface, we account for the finite cover height by
limiting the outer cutoff to $R\leq1.3H$, an empirical
factor not tested for SA.

Geometric size also places a lower bound on the
capacitance sensitivity of a planar layout. In the
absence of fixed external lengths that affect the
capacitance, such as the height of a cover, a uniform
dilation by a factor $1+\lambda$ scales the geometric
capacitance $C_\mathrm{geom}$ by the same factor. We define
$C_\mathrm{geom}$ as the capacitance $C$ excluding the
fixed junction capacitance. The edge at point $\mathbf{x}$,
measured from the center of dilation, moves by
$\lambda\,\mathbf{x}\cdot\mathbf{n}$ along its outward unit
normal $\mathbf{n}$. Let $M$ denote the set of displaced edges and $F$
the set of edges held fixed during the capacitance
calculations. Defining $G(s)=\delta C/\delta b(s)$,
we obtain
\begin{equation}
\begin{aligned}
    C_{\mathrm{geom}}
    &= \int_{M\cup F}
    (\mathbf{x}\cdot\mathbf{n})G(s)\,ds, \quad
    CX &= \int_M G(s)\,ds.
\end{aligned}
\end{equation}
Provided that the fixed edges make a nonpositive
contribution to the dilation integral and that
$\mathbf{x}\cdot\mathbf{n}\leq\rho$ on $M$,
the nonnegativity of $G(s)$ [Eq.~(8)] implies
\begin{equation}
    X \geq \frac{C_{\mathrm{geom}}}{C\rho}.
\end{equation}
The derivation and the conditions on the fixed
edges are given in Appendix \ref{app:outer-length}.
With $R\approx0.6/X$, the predicted
participation $p=KX\ln[0.6/(Xr_0)]$ increases with $X$
whenever $Xr_0<0.2$, which holds for all layouts
considered here. For a layout of a given size, the estimated participation
therefore has a floor obtained by setting
$X=C_\mathrm{geom}/(C\rho)$. This is a bound on the estimate
rather than the participation itself: an isolated disk,
which saturates the bound on $X$, has an edge
participation below the floor
(Appendix~\ref{app:outer-length}). For the layout with
one neighboring qubit, the main capacitor pads fit in a
$400\times400\um$ square. Taking half its diagonal,
$\rho=283\um$, yields a floor, for dielectric half-spaces,
of about one-fifth of the predicted participation. The
readout coupler extends slightly beyond this distance, so
$\rho$ is a nominal size, and the bound does not cover the
finite substrate and grounded box of the simulation domain.

\section{Validation} \label{sec: Validation}

We test Eq.~(\ref{eq:rule}) against reference
calculations based on direct integration of the electric field or surface
charge density. Reference calculations for coplanar lines use the exact
analytical charge distribution, whereas two-dimensional
cross-sections are treated using high-order finite
elements in NGSolve~\cite{schoberl1997} and boundary
elements refined to $3\nm$ near each corner. For the capacitor pads, the
transmon geometries of Ref.~\cite{wang2015} and the
complete qubit layouts, we use boundary-element
calculations on a dielectric half-space. Boundary-element meshes of up to 33\,000 rectangular
elements are progressively refined toward each metal
edge. From the computed surface charge density, we
extract the edge-field amplitude $\kappa$ at distances
between 0.3 and $1.2\um$ from each edge and extrapolate
the field from $0.3\um$ down to $r_0$ using its
$1/\sqrt{r}$ dependence. Below $0.3\um$, this reference shares
the $1/\sqrt{r}$ form and the inner cutoff $r_0$ of
Eq.~(\ref{eq:rule}). The three-dimensional comparisons therefore test the estimates of $X$ and $R$. Two-dimensional calculations resolve the field down to $3\nm$ and additionally test the near-edge approximation and calibration of $r_0$.

We perform the three-dimensional finite-element
calculations with Palace~\cite{palace} 0.20.0, on meshes
generated by Gmsh~\cite{geuzaine2009} 4.15.2.
The simulation domain consists of a
$2.4\times2.5$\,mm ground plane on a $0.5$\,mm
silicon substrate ($\es=11.45\,\eo$), with 1\,mm
of vacuum above the substrate and grounded outer
boundaries. We model the metal as an infinitesimally thin
sheet and use second-order elements of characteristic
size $h$ along the metal edges and $h/4$ along
the junction leads.

\subsection{Coplanar lines, pads and transmon shapes}
\label{sec:shapes}

Across the 135 comparisons in Fig.~\ref{fig:checks},
spanning three and a half orders of magnitude in surface
participation, the predictions agree with the reference
calculations to within 10\% in 127 cases.
Predictions from Eq.~(\ref{eq:rule}) agree to within
approximately 2\% with both the analytical MS and SA
results for long pads~\cite{murray2018} and our direct
surface-charge integrals for the MS participation of four
pad pairs. Its MS predictions for the ten transmon geometries
of Ref.~\cite{wang2015} agree with our direct integrals to
within 6\%; one length shared by seven of these designs,
not given in their drawings, was fitted.

To test the transferability of the calibration, we
consider nine strips for each of eight edge profiles,
spanning gaps of 10 to $90\um$ and conductor widths of
60 to $400\um$. Calibrating $r_0$ on a single structure
for each profile and interface gives participations that
agree with the two-dimensional reference calculations to
within 1.5\% for the MS and SA interfaces and 1\% for the
MA interface.

Calibrated on one transmission line of
Ref.~\cite{acharya2026}, Eq.~(\ref{eq:rule}) predicts the
published participations of five other lines to within
5\% for all three interfaces. With one calibration
structure per paper and fabrication process, it predicts
the participations of
geometries from four further
studies~\cite{wenner2011,martinis2022,sesq2026,lahtinen2020}
to within 7\% in 16 of 18 cases and to within 11\% in all
18. The prediction for a transmission line above a buried
ground plane~\cite{sesq2026} agrees to within
approximately 5\%.

For thick metal films, displacing each conductor
face according to Eq.~(\ref{eq:face}) reproduces the
reference participations to within 1\%. Adding the cover contribution to Eq.~(\ref{eq:rule}) for
thick strips in a uniform medium beneath a grounded cover
overestimates the participation of all metal faces by up
to 14\%, with the largest discrepancies occurring when the
cover height $H$ is smaller than $R$.
We separately test the MS participation of thin strips
on silicon for five strip pairs and five cover heights
ranging from $5$ to $200\um$. Without an upper bound on
$R$, Eq.~(\ref{eq:rule}) gives relative errors of up to
49\% across these 25 cases. Limiting the outer cutoff
to $R\leq2H$ reduces the maximum relative error to
13.5\%. An empirical limit of $R\leq1.3H$, determined
from the same 25 cases, further reduces it to 7\%.

The eight comparisons outside 10\% are the four MA values
of the lines of Ref.~\cite{acharya2026} computed with
constants from our own strips (22 to 26\% low) and the two
thick-metal strips under covers at 20 and $50\um$
($+14\%$ and $+10\%$). The remaining two are the widest
line of Ref.~\cite{lahtinen2020} ($-11\%$) and design D of
Ref.~\cite{wang2015} compared with its published value
($-14\%$, against $+0.1\%$ for our direct integral).

\begin{table}
\caption{Contributions of individual circuit components
to the capacitance sensitivity and surface loss for
the qubit layout with six neighboring qubits and
junction leads. Each component's contribution to
$X$ is obtained by displacing that component alone.
The corresponding contribution to surface loss is
calculated from the boundary-element field.
All values are expressed as percentages.}

\label{tab:groups}
\begin{ruledtabular}
\begin{tabular}{lcc}
Part & Share of $X$ & Share of the loss \\ \hline
Pads & 62.5 & 67.3 \\
Coupling pads & 17.4 & 14.6 \\
Junction leads & 17.3 & 15.6 \\
Readout and drive & 2.2 & 1.6 \\
Ground & 1.1 & 0.9 \\
\end{tabular}
\end{ruledtabular}
\end{table}

\subsection{Complete qubit layouts}
\label{sec:cells}

Figure~\ref{fig:systems}(a) shows the six complete
qubit layouts considered here. Each contains two
$150\times400\um$ capacitor pads on silicon,
separated by either 40 or $100\um$. Up to six neighboring
qubits appear as $20\times100\um$ coupling pads placed
$30\um$ from the main capacitor pads. Every layout also
has a readout coupler, $30\um$ beyond one pad, and a
drive line, both formed from
$20\um$ traces in $12\um$ slots. The junction leads taper
from 10 to $4\um$ and face each other across a $6\um$
junction gap.

We calculate $C_\pm$ for displacements of $\pm1.5\um$ with
$h=5\um$ and add a fixed junction capacitance of 2\,fF to
each. For the MS interface, we use the equivalent inner cutoff
$r_0=16.5\nm$ obtained for the lines of
Ref.~\cite{acharya2026}, with widths and gaps of 3 to
$60\um$, a $0.1\um$ trench and that paper's material stack
($\es=11.9\,\eo$; metal thickness $0.1\um$ assumed). This
cutoff is obtained by requiring the exact field of a flat
metal sheet to reproduce the MS participation of the real
edge calculated using two-dimensional finite elements.
Its value varies by no more than $0.1\nm$ among the four
lines. Table~\ref{tab:c}
gives a larger value for its trench row, $17.6\nm$, because
it leaves out the last $3\nm$ at each corner; integrated to
the corner, the same strips give $15.7\nm$.

We assume that an offset of the metal pattern leaves the
junction geometry unchanged and therefore hold the facing
ends of the junction leads fixed. Displacing these ends
would contribute 9--14\% of the total capacitance
sensitivity.

Figure~\ref{fig:systems}(b) displays the eigenmode mesh of
Sec.~\ref{sec:mesh} near a junction lead, and
Figs.~\ref{fig:systems}(c) and~\ref{fig:systems}(d) map
the electric field and the boundary-element surface
charge density.

\begin{figure}
\includegraphics{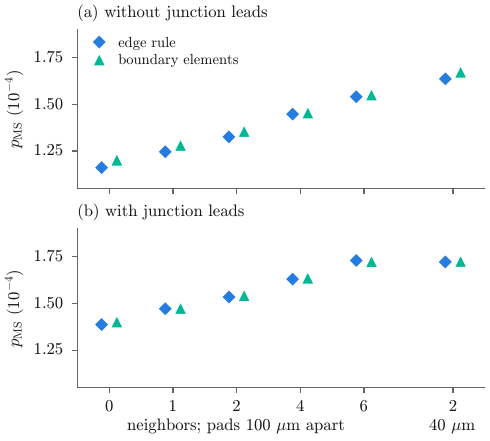}
\caption{MS participation of six qubit
layouts (a) without and (b) with junction leads.
Five layouts have a pad separation of $100\um$
and zero, one, two, four or six neighboring qubits.
The sixth layout has two neighboring qubits and
a pad separation of $40\um$. Diamonds show the
predictions of Eq.~(\ref{eq:rule}), and triangles
show the boundary-element calculations. The predictions
lie within 4\% of the boundary-element calculations.}

\label{fig:cells}
\end{figure}

Without junction leads, the predicted MS participation
is up to 4\% below the boundary-element reference
[Fig.~\ref{fig:cells}(a)]. Including the leads reduces
the discrepancy to at most 1.1\%, with one layout 0.3\%
above the reference [Fig.~\ref{fig:cells}(b)].

Equation~(\ref{eq:rule}) and the boundary-element
calculations agree that the MS participation rises with
the number of neighboring qubits. For layouts with
junction leads, adding one, two, four or six neighbors
raises the predicted participation by 6\%, 11\%, 17\% and
25\% relative to the isolated qubit. The corresponding
boundary-element calculations give increases of 5\%,
10\%, 17\% and 23\%. Both methods rank the six layouts
without junction leads in the same order. With leads, only
two layouts swap places: the one with six neighbors and
the one with two neighbors and a $40\um$ pad separation,
whose boundary-element participations differ by 0.07\%.

For layouts with junction leads, the closer agreement
partly reflects a cancellation of errors: holding the
facing ends of the junction leads fixed omits
approximately 7\% of the surface loss from the
prediction, whereas using a single outer cutoff $R$ for
the other narrow features overestimates their
contribution, largely offsetting this deficit. Because the cancellation
may depend on the width and taper of the junction leads,
we estimate an uncertainty of approximately 5\% in the
predicted participation for the layouts considered here.

We also consider two other geometries: a grounded cross
formed from two $300\times24\um$ arms with a coupling
claw, and a pair of interdigitated combs, each with six
$20\times80\um$ fingers. For both geometries, the
predicted participation agrees with the boundary-element
reference to within 2\%.

Displacing one circuit component at a time yields its
contribution to $X$; the contributions sum to the total
capacitance sensitivity to within 1\%. Each component's
share of $X$ agrees to within five percentage points with
its share of the surface loss in the boundary-element
calculation [Table~\ref{tab:groups}]. For the layout with
six neighboring qubits, the main capacitor pads account
for 67\% of the calculated surface loss. Although they
occupy far less area than the main pads, the coupling pads
and junction leads together account for a further 30.2\%.

\section{Applications}

Beyond surface participation, we use the capacitance
sensitivity $X$ to correct coarse-mesh simulations, predict
etch-induced frequency shifts and compare layouts of equal
capacitance; $X$ can also be measured on fabricated
transmons. We first examine how the displacement, the mesh
and a learned capacitance model affect the calculated $X$.

\subsection{Computing the capacitance sensitivity}
\label{sec:runs}

\begin{figure}
\includegraphics{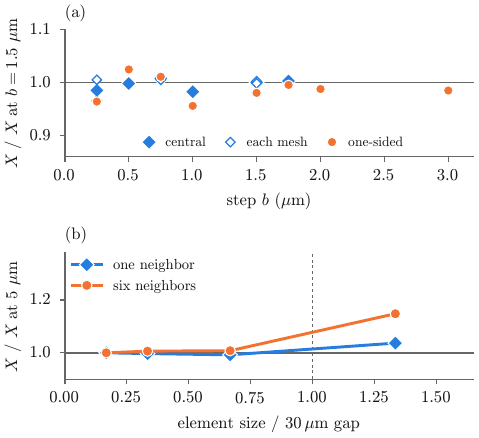}
\caption{Dependence of the calculated capacitance
sensitivity on edge displacement and mesh resolution.
(a) Capacitance sensitivity $X$ of the layout with one
neighboring qubit as a function of
the displacement $b$, normalized to its value at
$b=1.5\um$. Filled markers show central differences
(the mean of two meshes where both exist), and open
markers show $X$ calculated on each of two independently
generated meshes. The central difference varies by less than
2\% for displacements up to $1.75\um$. One-sided
differences from $b=0$ (orange circles) vary by less than 5\%.
(b) Dependence of $X$ on mesh element size for the
layouts with one (blue) and six (orange) neighboring
qubits, for displacements of $\pm1.5\um$, normalized to the
value obtained with $5\um$ elements. The dotted
line marks the $30\um$ gap width.}

\label{fig:choose}
\end{figure}

Although relative numerical errors common to both
capacitance calculations cancel in $C_+/C_-$, even a small
difference between the errors can produce a substantial
error in $X$. For the layout
with one neighboring qubit, $C_+$ and $C_-$ differ by 6\%,
so a 1\% error in either capacitance alone would change $X$
by approximately 17\% (Appendix~\ref{app:numerical-error}).

The displacement $b$ must be large enough to
distinguish the change in capacitance from numerical
noise, yet small enough to preserve the geometry of
narrow metal features. For the same layout, the central
difference stays within 2\% of its value at $b=1.5\um$ for
displacements between 0.25 and $1.75\um$
[Fig.~\ref{fig:choose}(a)]. Displacements below $0.5\um$
make $X$ increasingly dependent on the mesh: at
$b=0.25\um$, two independently generated meshes yield
values that differ by 4\%. At the other extreme, a $2\um$
contraction would reduce the junction leads to zero width
where they taper to $4\um$.

For mesh elements smaller than the $30\um$ gaps
separating the pads from the coupling pads and the
readout coupler, the calculated $X$ remains within 1\%
of the value obtained with $5\um$ elements
[Fig.~\ref{fig:choose}(b)]. Increasing the element size
to 1.3 times the gap width leads to an overestimate of
$X$ by up to 15\%.

We also test whether a learned capacitance model makes
errors that are correlated closely enough between the two
displaced layouts to cancel in $C_+/C_-$. Across 20 layouts from the QCap dataset~\cite{qcap2026}
with displacements of $\pm1.5\um$, the capacitance errors
for the two displaced layouts have a correlation
coefficient of 0.89. Capacitance sensitivities obtained
from the model differ from our finite-element values by
approximately 6\% (root mean square), with a maximum
difference of 14\%. On three processor cores, the median
calculation time is 0.4\,s per displaced layout. For
the six of these layouts with rectangular pads, we compare
the predicted MS participation with an independent
boundary-element calculation. With $X$ from QCap,
Eq.~(\ref{eq:rule}) predicts participations within 10\% of
the boundary-element values; with $X$ from the
boundary-element calculation itself, its predictions fall
3--5\% below them.

\subsection{Coarse-mesh corrections}
\label{sec:mesh}

An existing finite-element simulation may underestimate
surface participation when its mesh does not resolve the
field near the metal edges. A mesh with characteristic element size $h$ resolves
the edge field down to an effective numerical cutoff
$\beta h$, where the coefficient $\beta$ is calibrated
once for a given element type and meshing procedure. To
estimate the energy stored closer to the edge, we extend
the $1/\sqrt{r}$ dependence of the edge field from
$\beta h$ down to the inner cutoff $r_0$. The corrected
participation is then
\begin{equation}
p=p_h+KX\ln\frac{\beta h}{r_0},
\label{eq:refine}
\end{equation}
where $p_h$ is the participation obtained directly
from the mesh.

For second-order elements in two dimensions, we
obtain $\beta=0.107$. For straight transmission
lines in our three-dimensional meshes, $\beta$
ranges from 0.11 to 0.13 for narrow ($18\um$)
gaps and from approximately 0.10 to 0.18 for
wider ($90\um$) gaps.

Consider a straight transmission line with a $30\um$
conductor and $18\um$ gaps. Three-dimensional simulations
with element sizes of 16, 8 and $4\um$ recover only 29\%,
37\% and 49\% of its exact participation, respectively.
Applying Eq.~(\ref{eq:refine}) with the two-dimensional
value $\beta=0.107$ raises these fractions to 100\%, 98\%
and 99\%. For the complete qubit layouts, we use $\beta=0.17$,
calibrated by matching the eigenmode participations of
earlier test layouts to their boundary-element values.
On $4\um$ meshes, the uncorrected eigenmode simulations
for the complete layouts recover 49--51\% of the
boundary-element participation, whereas the corrected
results agree to within 5\%.

Equation~(\ref{eq:refine}) can be applied directly to the
eigenmode simulations used for energy-participation
analysis~\cite{minev2021}. The effective numerical cutoff
$\beta h$ corresponds to the edge cell in moment-method
calculations of conductor loss~\cite{huang2021}.

\subsection{Etch tolerance and circuit design}
\label{sec:etch}

\begin{figure}
\includegraphics{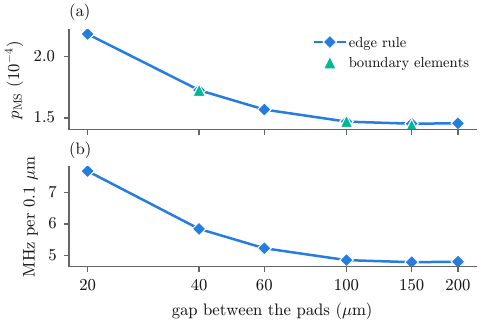}
\caption{Effect of pad separation on MS participation
and on the frequency shift from over-etching, for the
layout with one neighboring qubit. The capacitance stays
within 0.4\% of 58.3\,fF at every separation.
(a) MS participation predicted by Eq.~(\ref{eq:rule})
(diamonds) and obtained from boundary-element
calculations (triangles).
(b) Predicted frequency increase of a $5$\,GHz
qubit for a uniform over-etch of $0.1\um$.}
\label{fig:trend}
\end{figure}

In the harmonic approximation, the resonance
frequency of a qubit at fixed inductance varies
as $\omega\propto C^{-1/2}$. A uniform over-etch that
moves the metal edges back by a distance $\delta$
therefore raises the frequency by the fraction
\[
\frac{\Delta\omega}{\omega}
\simeq\frac{1}{2}X\delta.
\]
For the six qubit layouts with junction leads in
Fig.~\ref{fig:systems}, an over-etch of $0.1\um$ increases
the frequency of a $5$\,GHz qubit by 4.5--5.8\,MHz with
the facing ends of the junction leads held fixed, and by
5.3--6.5\,MHz if they retreat too.

At fixed capacitance, reducing $X$ can lower both the
surface participation [Eq.~(\ref{eq:rule})] and the
etch-induced frequency shift. To illustrate this, we vary
the separation between the capacitor pads of the layout
with one neighboring qubit, adjusting their length to keep
the capacitance within 0.4\% of 58.3\,fF
(Fig.~\ref{fig:trend}).

Increasing the pad separation from 20 to $100\um$
reduces the predicted MS participation by one-third
[Fig.~\ref{fig:trend}(a)] and the frequency shift caused
by a $0.1\um$ over-etch from 7.7 to 4.9\,MHz
[Fig.~\ref{fig:trend}(b)]. Beyond a separation of
$100\um$, neither quantity changes by more than 2\%. At
separations of 40, 100 and $150\um$, the predicted
participations agree with boundary-element calculations
to within 1\% [Fig.~\ref{fig:trend}(a)].

\subsection{Experimental applications}
\label{sec:bias}

Capacitance sensitivity could be determined
experimentally by comparing two otherwise identical
transmons~\cite{koch2007}, one with its metal pattern
expanded uniformly by a distance $b$. Their transition
frequencies and anharmonicities then provide a measure of
the difference in capacitance.

For a ratio of Josephson to charging energy
$E_J/E_C=50$, we calculate the transmon spectrum
and average over the offset charge. At fixed
Josephson energy, the anharmonicity $\alpha$ and
transition frequency $f$ have logarithmic
sensitivities
\[
\frac{\dd\ln|\alpha|}{\dd b}=-1.09X,
\qquad
\frac{\dd\ln f}{\dd b}=-0.47X.
\]

Because it is less sensitive to variations in Josephson
energy, the anharmonicity is better suited to this
measurement than the transition frequency. For the layout with one
neighboring qubit and $E_C/h=332$\,MHz, a 2\% variation in
$E_J$ changes the transition frequency by approximately
66\,MHz and the anharmonicity by only 0.7\,MHz. For two transmons with $b=0$ and $2\um$, we estimate
that the anharmonicity alone determines $X$ to within
7\%, assuming a measurement uncertainty of 0.3\,MHz and
a 2\% difference in $E_J$, and accounting for the
offset-charge dispersion. Fitting the transition frequency and anharmonicity
simultaneously accounts for the difference in $E_J$
and reduces the estimated uncertainty in $X$ to 5\%.
The remaining uncertainty arises from measurement
error, offset-charge dispersion and a 3\% uncertainty
in the junction capacitance.

Comparing two transmons in this way is the dielectric
analog of determining the kinetic-inductance fraction from
transmission lines of different
widths~\cite{gao2006,li2022}. The measurement tests the
calculated capacitance sensitivity $X$ but not the inner
cutoff $r_0$, which requires a separate calibration.

We also test whether the method used to calculate
participation changes the fit to measured qubit lifetimes.
For 17 transmons spanning the ten geometries of
Ref.~\cite{wang2015}, we fit the published decay rates to
\[
\frac{1}{T_1}=a\,p_\mathrm{MS}+\Gamma_0,
\]
where $a$ is the fitted slope and $\Gamma_0$ represents
a contribution to the relaxation rate that is independent
of $p_\mathrm{MS}$. We perform one fit using the MS participations of the
pads from Eq.~(\ref{eq:rule}), together with those of the
leads from Ref.~\cite{wang2015}, and a second fit using
the participations reported in Ref.~\cite{wang2015}.
The fitted slopes $a$ differ by less than 1\%. Since the
length shared by seven of the designs was fitted to the
published participations (Sec.~\ref{sec:shapes}), the
comparison is not independent for those designs. Within these limitations, the close agreement between the fitted slopes suggests that capacitance-based estimates of the pad participations may be useful for extracting effective dielectric loss tangents across devices fabricated using a common process.

\section{Conclusion}

We have shown that surface participation in planar
superconducting circuits can be estimated from two
capacitance calculations. The method exploits the common
dependence of the electric energy stored near metal edges
and the capacitance sensitivity on the squared edge-field
amplitude [Eqs.~(\ref{eq:edgelayer}) and~(\ref{eq:dcdb})].

Calibrating the inner cutoff $r_0$ on a single strip
allows us to predict the participations of strips with
different widths and gaps but the same edge profile to
within 1.5\% for the MS and SA interfaces and 1\% for the
MA interface. For the six complete qubit layouts of
Sec.~\ref{sec:cells}, the predicted MS participations
agree with boundary-element calculations to within 4\%.

The same capacitance sensitivity predicts frequency
shifts due to over-etching, allowing layouts of equal
capacitance to be compared in terms of surface
participation and etch tolerance (Sec.~\ref{sec:etch}).
It also provides a correction to coarse-mesh eigenmode
simulations (Sec.~\ref{sec:mesh}). On $4\um$ meshes, uncorrected
simulations of the six complete qubit layouts recover only
49--51\% of the boundary-element participation. Applying
Eq.~(\ref{eq:refine}) brings the estimates within 5\%
of the reference values.

The method applies most directly to the MS and SA
interfaces of planar circuits. At the MA interface, the calibrated $r_0$ depends strongly
on the edge profile, since the film sidewalls account for
40--50\% of the participation in our calculations (Sec.~\ref{sec:lengths}). Narrow junction
leads introduce an estimated uncertainty of approximately
5\% for the layouts considered here. For coplanar lines
whose gap $g$ and conductor width $w$ differ by more than a
factor of ten, $R=gw/\sqrt{g^2+w^2}$ should replace the
estimate $R\approx0.6/X$ (Sec.~\ref{sec:lengths}).

For metal features narrower than about $1\um$, which
remain untested, the outer cutoff of each edge is likely
determined by the width rather than by $0.6/X$. We have not treated the junction
itself~\cite{smirnov2024}, rough or undercut edges, or
dielectric layers whose properties vary between edges. Bulk dielectric loss,
vortices and radiation also lie outside the model.
Displacing one component at a time apportions the surface
loss among circuit components (Table~\ref{tab:groups}), but
resolving its distribution within a component still
requires a field calculation.

An experimental test would be to compare the relaxation
times of transmons fabricated using the same process
and designed to have similar capacitances but different
capacitance sensitivities. Such a comparison would test
whether the predicted differences in surface participation
account for the observed differences in relaxation rates.

By reducing the calculation of surface participation to
two capacitance calculations and a calibrated inner
cutoff, this method allows dielectric loss to be
considered alongside capacitance and coupling during
the design of superconducting circuits.

\section*{Data and code}

The method is available as the Python package
\texttt{capsurf} (\texttt{pip install capsurf}). Given two
capacitance matrices, the command \texttt{python -m capsurf}
returns $X$, $p$ and the frequency shift from a $0.1\um$
over-etch. The source code, the data and the scripts that
generate every figure and number are available at
\url{https://github.com/joeyyaker/capsurf}, and version 1.0.0
is archived on Zenodo~\cite{capsurf2026}.

\section*{AI Use Disclosure}

Claude (Anthropic; models Opus 5.5, Opus 5.6, Fable 5.2 and
Sonnet 5.5, used through Claude Code) assisted with writing
and debugging the code, running the simulations, analyzing
the data, preparing the figures, checking derivations, and
drafting and editing the text. The authors directed the work,
compared the results with closed-form, published and
independently computed references, reviewed all AI output,
and take full responsibility for the content.

\appendix

\section{Numerical error and mesh cancellation}
\label{app:numerical-error}

To examine the numerical error associated with extracting
surface participation from two capacitance calculations,
we write the computed capacitances as
\begin{equation}
    \Tilde{C}_\pm = C_\pm (1+\eta_\pm),
\end{equation}
where $C_\pm=C(\pm b)$ are the capacitances of the displaced layouts and $\eta_\pm$ the corresponding relative mesh errors. Let $X=\left.\partial_u\ln C(u)\right|_{u=0}$ denote the capacitance sensitivity at the nominal geometry and $X_b=\ln(C_+/C_-)/(2b)$ its exact central finite-difference approximation. Using Eq.~(2), the extracted capacitance sensitivity is
\begin{equation}
    \widetilde{X}_b = X_b
    + \frac{1}{2b}
    \ln\left(\frac{1+\eta_+}{1+\eta_-}\right).
\end{equation}
Taylor expanding to leading order in the displacement $b$ and the relative mesh errors $\eta_\pm$ gives
\begin{equation}
    \widetilde{X}_b-X \simeq
    \frac{b^2}{6}
    \left.\frac{\partial^3\ln C(u)}
    {\partial u^3}\right|_{u=0}
    +\frac{\eta_+-\eta_-}{2b},
\end{equation}
where the first part represents the finite difference error and the second part is the differential mesh error. Thus, large displacements introduce higher-order geometrical corrections, while small displacements amplify differences in mesh errors. The differential mesh error vanishes for identical relative mesh errors. For the numerical example in Fig.~\ref{fig:steps}, with $C_+=60.05\,\mathrm{fF}$ and $C_-=56.65\,\mathrm{fF}$, keeping the mesh contribution to the relative error in $X$ below $1\%$ requires approximately
\begin{equation}
    |\eta_+ - \eta_-| < 5.83 \times 10^{-4}.
\end{equation}
For these two capacitances, the relative mesh errors must
therefore agree to within approximately $0.058$ percentage
points. The individual
capacitance errors may be considerably larger, provided
that they are sufficiently correlated between the two
displaced layouts.

\section{Effective outer cutoff and geometric bound}
\label{app:outer-length}

\subsection{Effective outer cutoff}
\label{sec:outer-length-average}

The outer cutoff can differ between a narrow lead and a wide pad. Let \(b_e\) denote the outward displacement of edge \(e\) with all other edges fixed. At the nominal layout we have
\begin{equation}
      X_e=\left.\frac{\partial\ln C}{\partial b_e}\right|_{b_e=0}, \quad X=\sum_{e\in M}X_e ,
  \label{eq:outer-edge-weights}
\end{equation}
where \(M\) is the set of edges moved in the two capacitance calculations. Equation~\eqref{eq:dcdb} gives \(X_e\geq 0\). Let \(R_e\) be the outer cutoff at edge \(e\). For an interface with common prefactor \(K\) and inner cutoff \(r_0\), summing Eq.~\eqref{eq:edgelayer} over the edges gives
\begin{equation}
  p_{\mathrm{edge}}=K\sum_{e\in M} X_e \ln\!\left(\frac{R_e}{r_0}\right).
  \label{eq:outer-edge-sum}
\end{equation}
For \(X>0\), the weights \(w_e=X_e/X\) sum to unity. We define
\begin{align}
  \ln\!\left(\frac{R_{\mathrm{eff}}}{r_0}\right)
    &=\sum_{e\in M}w_e\ln\!\left(\frac{R_e}{r_0}\right), \quad
  R_{\mathrm{eff}}&=\prod_{e\in M} R_e^{w_e}.
  \label{eq:outer-geometric-mean}
\end{align}
With this weighted geometric mean, the sum reduces to
\begin{equation}
  p_{\mathrm{edge}}=KX\ln\!\left(\frac{R_{\mathrm{eff}}}{r_0}\right).
  \label{eq:outer-effective-p}
\end{equation}
This identity holds for any distribution of the \(R_e\). The two capacitances give a finite-difference estimate of \(X\) but leave the individual \(R_e\) undetermined. For coplanar lines with gap and conductor width within a factor of ten, \(XR_{\mathrm{eff}}\) ranges from about \(0.5\) to \(0.75\). We therefore use \(R_{\mathrm{eff}}\simeq 0.6/X\) to estimate the participation,
\begin{equation}
  \widehat p(X)=KX\ln\!\left(\frac{0.6}{Xr_0}\right).
  \label{eq:outer-estimator}
\end{equation}
The error due to this choice of outer cutoff alone is
\begin{equation}
  \frac{\widehat p-p_{\mathrm{edge}}}{p_{\mathrm{edge}}} =\frac{\ln[0.6/(XR_{\mathrm{eff}})]}{\ln(R_{\mathrm{eff}}/r_0)} .
  \label{eq:outer-error}
\end{equation}
For example, a factor of two in the outer cutoff changes the participation by about \(9\%\) for \(R_{\mathrm{eff}}=31\um\) and \(r_0=16.5\nm\). To see how the normalization enters, write \(C=C_{\mathrm{geom}}+C_J\), with \(C_J\) a fixed lumped junction capacitance. Then
\begin{equation}
  X=\frac{C_{\mathrm{geom}}}{C}\,
    \frac{\partial\ln C_{\mathrm{geom}}}{\partial b}.
  \label{eq:outer-dilution}
\end{equation}
Adding \(C_J\) at fixed voltage leaves the edge fields and the weights \(w_e\) unchanged. The resulting change in the inferred outer cutoff \(0.6/X\) reflects the approximation in Eq.~\eqref{eq:outer-estimator}.

\subsection{Geometric bound and estimated floor} \label{sec:outer-geometry-bound}

For a flat layout between dielectric half-spaces, a uniform dilation by \(1+\lambda\) multiplies \(C_{\mathrm{geom}}\) by the same factor. This scaling assumes that no fixed external length, such as the distance to a grounded cover, affects the capacitance. At voltage \(V\), Eq.~\eqref{eq:dcdb} gives the capacitance derivative per unit length,
\begin{equation}
  G(s)\equiv\frac{\delta C}{\delta b(s)} =\frac{\pi(\eo+\es)}{4V^2}\kappa^2(s)\geq 0 ,
  \label{eq:outer-local}
\end{equation}
where \(\kappa(s)\) is the edge-field amplitude. The displacement \(b\) moves \(M\) and leaves the remaining edges \(F\) fixed, so \(CX=\int_M G(s)\,ds\). A dilation displaces both sets normally by \(\lambda\,\mathbf{x}\cdot\mathbf{n}\), where \(\mathbf{x}\) is measured from the center of dilation and \(\mathbf{n}\) is the outward in-plane normal. Equating terms linear in \(\lambda\) gives
\begin{equation}
  C_{\mathrm{geom}}= \int_{M\cup F}(\mathbf{x}\cdot\mathbf{n})G(s)\,ds .
  \label{eq:outer-dilation}
\end{equation}

Choose \(\rho>0\) such that \(\mathbf{x}\cdot\mathbf{n}\leq\rho\) on \(M\). If \(F\) is empty or its contribution to the dilation integral is nonpositive, then
\begin{equation}
  C_{\mathrm{geom}}\leq\rho\,CX,\quad X\geq X_{\min}\equiv\frac{C_{\mathrm{geom}}}{C\rho}.
  \label{eq:outer-x-bound}
\end{equation}
For two flat lead ends facing one another across the junction gap, placing the origin in the gap gives \(\mathbf{x}\cdot\mathbf{n}\leq0\) on both ends. For fixed \(K\) and \(r_0\),
\begin{equation}
  \frac{d\widehat p}{dX} =K\left[\ln\!\left(\frac{0.6}{Xr_0}\right)-1\right].
  \label{eq:outer-monotonicity}
\end{equation}
Hence, for \(0<Xr_0<0.6/\mathrm{e}\), Eq.~\eqref{eq:outer-x-bound} implies
\begin{equation}
  \widehat p(X)\geq\widehat p_{\min} \equiv KX_{\min}\ln\!\left(\frac{0.6}{X_{\min}r_0}\right).
  \label{eq:outer-model-floor}
\end{equation}

Equation~\eqref{eq:outer-model-floor} bounds the estimate \(\widehat p\). To see why this distinction matters, consider an isolated disk of radius \(a\) with \(C_J=0\). For \(\rho=a\), \(X=X_{\min}=1/a\) and \(R_{\mathrm{eff}}=a/2\), giving
\begin{equation}
  \widehat p_{\min}-p_{\mathrm{edge}}^{\mathrm{disk}} =\frac{K}{a}\ln(1.2)>0 .
  \label{eq:outer-disk-check}
\end{equation}
The disk saturates the bound on \(X\), yet its edge participation lies below the estimated floor. For the layout with one neighboring qubit, taking \(\rho=283\um\) as a reference size, \(C=58.3\,\mathrm{fF}\) and \(C_J=2\,\mathrm{fF}\) gives \(X_{\min}\simeq 0.00341\um^{-1}\). With \(X=0.0194\um^{-1}\) and \(r_0=16.5\nm\), we obtain \(\widehat p/\widehat p_{\min}\simeq 4.62\). Here \(\rho\) is a nominal size. Applying the bound to the full layout requires \(\mathbf{x}\cdot\mathbf{n}\leq\rho\) on the readout coupler as well.

\bibliography{refs}

\begin{thebibliography}{32}%
\makeatletter
\providecommand \@ifxundefined [1]{%
 \@ifx{#1\undefined}
}%
\providecommand \@ifnum [1]{%
 \ifnum #1\expandafter \@firstoftwo
 \else \expandafter \@secondoftwo
 \fi
}%
\providecommand \@ifx [1]{%
 \ifx #1\expandafter \@firstoftwo
 \else \expandafter \@secondoftwo
 \fi
}%
\providecommand \natexlab [1]{#1}%
\providecommand \enquote  [1]{``#1''}%
\providecommand \bibnamefont  [1]{#1}%
\providecommand \bibfnamefont [1]{#1}%
\providecommand \citenamefont [1]{#1}%
\providecommand \href@noop [0]{\@secondoftwo}%
\providecommand \href [0]{\begingroup \@sanitize@url \@href}%
\providecommand \@href[1]{\@@startlink{#1}\@@href}%
\providecommand \@@href[1]{\endgroup#1\@@endlink}%
\providecommand \@sanitize@url [0]{\catcode `\\12\catcode `\$12\catcode
  `\&12\catcode `\#12\catcode `\^12\catcode `\_12\catcode `\%12\relax}%
\providecommand \@@startlink[1]{}%
\providecommand \@@endlink[0]{}%
\providecommand \url  [0]{\begingroup\@sanitize@url \@url }%
\providecommand \@url [1]{\endgroup\@href {#1}{\urlprefix }}%
\providecommand \urlprefix  [0]{URL }%
\providecommand \Eprint [0]{\href }%
\providecommand \doibase [0]{https://doi.org/}%
\providecommand \selectlanguage [0]{\@gobble}%
\providecommand \bibinfo  [0]{\@secondoftwo}%
\providecommand \bibfield  [0]{\@secondoftwo}%
\providecommand \translation [1]{[#1]}%
\providecommand \BibitemOpen [0]{}%
\providecommand \bibitemStop [0]{}%
\providecommand \bibitemNoStop [0]{.\EOS\space}%
\providecommand \EOS [0]{\spacefactor3000\relax}%
\providecommand \BibitemShut  [1]{\csname bibitem#1\endcsname}%
\let\auto@bib@innerbib\@empty
\bibitem [{\citenamefont {Gao}\ \emph {et~al.}(2008)\citenamefont {Gao},
  \citenamefont {Daal}, \citenamefont {Vayonakis}, \citenamefont {Kumar},
  \citenamefont {Zmuidzinas}, \citenamefont {Sadoulet}, \citenamefont {Mazin},
  \citenamefont {Day},\ and\ \citenamefont {Leduc}}]{gao2008}%
  \BibitemOpen
  \bibfield  {author} {\bibinfo {author} {\bibfnamefont {J.}~\bibnamefont
  {Gao}}, \bibinfo {author} {\bibfnamefont {M.}~\bibnamefont {Daal}}, \bibinfo
  {author} {\bibfnamefont {A.}~\bibnamefont {Vayonakis}}, \bibinfo {author}
  {\bibfnamefont {S.}~\bibnamefont {Kumar}}, \bibinfo {author} {\bibfnamefont
  {J.}~\bibnamefont {Zmuidzinas}}, \bibinfo {author} {\bibfnamefont
  {B.}~\bibnamefont {Sadoulet}}, \bibinfo {author} {\bibfnamefont {B.~A.}\
  \bibnamefont {Mazin}}, \bibinfo {author} {\bibfnamefont {P.~K.}\ \bibnamefont
  {Day}},\ and\ \bibinfo {author} {\bibfnamefont {H.~G.}\ \bibnamefont
  {Leduc}},\ }\bibfield  {title} {\bibinfo {title} {Experimental evidence for a
  surface distribution of two-level systems in superconducting lithographed
  microwave resonators},\ }\href {https://doi.org/10.1063/1.2906373} {\bibfield
   {journal} {\bibinfo  {journal} {Appl. Phys. Lett.}\ }\textbf {\bibinfo
  {volume} {92}},\ \bibinfo {pages} {152505} (\bibinfo {year} {2008})},\
  \Eprint {https://arxiv.org/abs/0802.4457} {arXiv:0802.4457} \BibitemShut
  {NoStop}%
\bibitem [{\citenamefont {M{\"u}ller}\ \emph {et~al.}(2019)\citenamefont
  {M{\"u}ller}, \citenamefont {Cole},\ and\ \citenamefont
  {Lisenfeld}}]{muller2019}%
  \BibitemOpen
  \bibfield  {author} {\bibinfo {author} {\bibfnamefont {C.}~\bibnamefont
  {M{\"u}ller}}, \bibinfo {author} {\bibfnamefont {J.~H.}\ \bibnamefont
  {Cole}},\ and\ \bibinfo {author} {\bibfnamefont {J.}~\bibnamefont
  {Lisenfeld}},\ }\bibfield  {title} {\bibinfo {title} {Towards understanding
  two-level-systems in amorphous solids: insights from quantum circuits},\
  }\href {https://doi.org/10.1088/1361-6633/ab3a7e} {\bibfield  {journal}
  {\bibinfo  {journal} {Rep. Prog. Phys.}\ }\textbf {\bibinfo {volume} {82}},\
  \bibinfo {pages} {124501} (\bibinfo {year} {2019})},\ \Eprint
  {https://arxiv.org/abs/1705.01108} {arXiv:1705.01108} \BibitemShut {NoStop}%
\bibitem [{\citenamefont {Wang}\ \emph {et~al.}(2015)\citenamefont {Wang},
  \citenamefont {Axline}, \citenamefont {Gao}, \citenamefont {Brecht},
  \citenamefont {Chu}, \citenamefont {Frunzio}, \citenamefont {Devoret},\ and\
  \citenamefont {Schoelkopf}}]{wang2015}%
  \BibitemOpen
  \bibfield  {author} {\bibinfo {author} {\bibfnamefont {C.}~\bibnamefont
  {Wang}}, \bibinfo {author} {\bibfnamefont {C.}~\bibnamefont {Axline}},
  \bibinfo {author} {\bibfnamefont {Y.~Y.}\ \bibnamefont {Gao}}, \bibinfo
  {author} {\bibfnamefont {T.}~\bibnamefont {Brecht}}, \bibinfo {author}
  {\bibfnamefont {Y.}~\bibnamefont {Chu}}, \bibinfo {author} {\bibfnamefont
  {L.}~\bibnamefont {Frunzio}}, \bibinfo {author} {\bibfnamefont {M.~H.}\
  \bibnamefont {Devoret}},\ and\ \bibinfo {author} {\bibfnamefont {R.~J.}\
  \bibnamefont {Schoelkopf}},\ }\bibfield  {title} {\bibinfo {title} {Surface
  participation and dielectric loss in superconducting qubits},\ }\href
  {https://doi.org/10.1063/1.4934486} {\bibfield  {journal} {\bibinfo
  {journal} {Appl. Phys. Lett.}\ }\textbf {\bibinfo {volume} {107}},\ \bibinfo
  {pages} {162601} (\bibinfo {year} {2015})},\ \Eprint
  {https://arxiv.org/abs/1509.01854} {arXiv:1509.01854} \BibitemShut {NoStop}%
\bibitem [{\citenamefont {Crowley}\ \emph {et~al.}(2023)\citenamefont
  {Crowley}, \citenamefont {McLellan}, \citenamefont {Dutta} \emph
  {et~al.}}]{crowley2023}%
  \BibitemOpen
  \bibfield  {author} {\bibinfo {author} {\bibfnamefont {K.~D.}\ \bibnamefont
  {Crowley}}, \bibinfo {author} {\bibfnamefont {R.~A.}\ \bibnamefont
  {McLellan}}, \bibinfo {author} {\bibfnamefont {A.}~\bibnamefont {Dutta}},
  \emph {et~al.},\ }\bibfield  {title} {\bibinfo {title} {Disentangling losses
  in tantalum superconducting circuits},\ }\href
  {https://doi.org/10.1103/PhysRevX.13.041005} {\bibfield  {journal} {\bibinfo
  {journal} {Phys. Rev. X}\ }\textbf {\bibinfo {volume} {13}},\ \bibinfo
  {pages} {041005} (\bibinfo {year} {2023})},\ \Eprint
  {https://arxiv.org/abs/2301.07848} {arXiv:2301.07848} \BibitemShut {NoStop}%
\bibitem [{\citenamefont {Gambetta}\ \emph {et~al.}(2017)\citenamefont
  {Gambetta}, \citenamefont {Murray}, \citenamefont {Fung}, \citenamefont
  {McClure}, \citenamefont {Dial}, \citenamefont {Shanks}, \citenamefont
  {Sleight},\ and\ \citenamefont {Steffen}}]{gambetta2017}%
  \BibitemOpen
  \bibfield  {author} {\bibinfo {author} {\bibfnamefont {J.~M.}\ \bibnamefont
  {Gambetta}}, \bibinfo {author} {\bibfnamefont {C.~E.}\ \bibnamefont
  {Murray}}, \bibinfo {author} {\bibfnamefont {Y.-K.-K.}\ \bibnamefont {Fung}},
  \bibinfo {author} {\bibfnamefont {D.~T.}\ \bibnamefont {McClure}}, \bibinfo
  {author} {\bibfnamefont {O.}~\bibnamefont {Dial}}, \bibinfo {author}
  {\bibfnamefont {W.}~\bibnamefont {Shanks}}, \bibinfo {author} {\bibfnamefont
  {J.~W.}\ \bibnamefont {Sleight}},\ and\ \bibinfo {author} {\bibfnamefont
  {M.}~\bibnamefont {Steffen}},\ }\bibfield  {title} {\bibinfo {title}
  {Investigating surface loss effects in superconducting transmon qubits},\
  }\href {https://doi.org/10.1109/TASC.2016.2629670} {\bibfield  {journal}
  {\bibinfo  {journal} {IEEE Trans. Appl. Supercond.}\ }\textbf {\bibinfo
  {volume} {27}},\ \bibinfo {pages} {1700205} (\bibinfo {year} {2017})},\
  \Eprint {https://arxiv.org/abs/1605.08009} {arXiv:1605.08009} \BibitemShut
  {NoStop}%
\bibitem [{\citenamefont {Ganjam}\ \emph {et~al.}(2024)\citenamefont {Ganjam},
  \citenamefont {Wang}, \citenamefont {Lu}, \citenamefont {Banerjee},
  \citenamefont {Lei}, \citenamefont {Krayzman}, \citenamefont {Kisslinger},
  \citenamefont {Zhou}, \citenamefont {Li}, \citenamefont {Jia}, \citenamefont
  {Liu}, \citenamefont {Frunzio},\ and\ \citenamefont
  {Schoelkopf}}]{ganjam2024}%
  \BibitemOpen
  \bibfield  {author} {\bibinfo {author} {\bibfnamefont {S.}~\bibnamefont
  {Ganjam}}, \bibinfo {author} {\bibfnamefont {Y.}~\bibnamefont {Wang}},
  \bibinfo {author} {\bibfnamefont {Y.}~\bibnamefont {Lu}}, \bibinfo {author}
  {\bibfnamefont {A.}~\bibnamefont {Banerjee}}, \bibinfo {author}
  {\bibfnamefont {C.~U.}\ \bibnamefont {Lei}}, \bibinfo {author} {\bibfnamefont
  {L.}~\bibnamefont {Krayzman}}, \bibinfo {author} {\bibfnamefont
  {K.}~\bibnamefont {Kisslinger}}, \bibinfo {author} {\bibfnamefont
  {C.}~\bibnamefont {Zhou}}, \bibinfo {author} {\bibfnamefont {R.}~\bibnamefont
  {Li}}, \bibinfo {author} {\bibfnamefont {Y.}~\bibnamefont {Jia}}, \bibinfo
  {author} {\bibfnamefont {M.}~\bibnamefont {Liu}}, \bibinfo {author}
  {\bibfnamefont {L.}~\bibnamefont {Frunzio}},\ and\ \bibinfo {author}
  {\bibfnamefont {R.~J.}\ \bibnamefont {Schoelkopf}},\ }\bibfield  {title}
  {\bibinfo {title} {Surpassing millisecond coherence in on chip
  superconducting quantum memories by optimizing materials and circuit
  design},\ }\href {https://doi.org/10.1038/s41467-024-47857-6} {\bibfield
  {journal} {\bibinfo  {journal} {Nat. Commun.}\ }\textbf {\bibinfo {volume}
  {15}},\ \bibinfo {pages} {3687} (\bibinfo {year} {2024})},\ \Eprint
  {https://arxiv.org/abs/2308.15539} {arXiv:2308.15539} \BibitemShut {NoStop}%
\bibitem [{\citenamefont {Murray}\ \emph {et~al.}(2018)\citenamefont {Murray},
  \citenamefont {Gambetta}, \citenamefont {McClure},\ and\ \citenamefont
  {Steffen}}]{murray2018}%
  \BibitemOpen
  \bibfield  {author} {\bibinfo {author} {\bibfnamefont {C.~E.}\ \bibnamefont
  {Murray}}, \bibinfo {author} {\bibfnamefont {J.~M.}\ \bibnamefont
  {Gambetta}}, \bibinfo {author} {\bibfnamefont {D.~T.}\ \bibnamefont
  {McClure}},\ and\ \bibinfo {author} {\bibfnamefont {M.}~\bibnamefont
  {Steffen}},\ }\bibfield  {title} {\bibinfo {title} {Analytical determination
  of participation in superconducting coplanar architectures},\ }\href
  {https://doi.org/10.1109/TMTT.2018.2841829} {\bibfield  {journal} {\bibinfo
  {journal} {IEEE Trans. Microwave Theory Tech.}\ }\textbf {\bibinfo {volume}
  {66}},\ \bibinfo {pages} {3724} (\bibinfo {year} {2018})},\ \Eprint
  {https://arxiv.org/abs/1712.05079} {arXiv:1712.05079} \BibitemShut {NoStop}%
\bibitem [{\citenamefont {Martinis}(2022)}]{martinis2022}%
  \BibitemOpen
  \bibfield  {author} {\bibinfo {author} {\bibfnamefont {J.~M.}\ \bibnamefont
  {Martinis}},\ }\bibfield  {title} {\bibinfo {title} {Surface loss
  calculations and design of a superconducting transmon qubit with tapered
  wiring},\ }\href {https://doi.org/10.1038/s41534-022-00530-6} {\bibfield
  {journal} {\bibinfo  {journal} {npj Quantum Inf.}\ }\textbf {\bibinfo
  {volume} {8}},\ \bibinfo {pages} {26} (\bibinfo {year} {2022})},\ \Eprint
  {https://arxiv.org/abs/2104.01544} {arXiv:2104.01544} \BibitemShut {NoStop}%
\bibitem [{\citenamefont {Lunin}\ \emph {et~al.}(2025)\citenamefont {Lunin},
  \citenamefont {Bal}, \citenamefont {Murthy}, \citenamefont {Zhu},
  \citenamefont {Grassellino},\ and\ \citenamefont {Romanenko}}]{lunin2025}%
  \BibitemOpen
  \bibfield  {author} {\bibinfo {author} {\bibfnamefont {A.}~\bibnamefont
  {Lunin}}, \bibinfo {author} {\bibfnamefont {M.}~\bibnamefont {Bal}}, \bibinfo
  {author} {\bibfnamefont {A.}~\bibnamefont {Murthy}}, \bibinfo {author}
  {\bibfnamefont {S.}~\bibnamefont {Zhu}}, \bibinfo {author} {\bibfnamefont
  {A.}~\bibnamefont {Grassellino}},\ and\ \bibinfo {author} {\bibfnamefont
  {A.}~\bibnamefont {Romanenko}},\ }\href@noop {} {\bibinfo {title} {Analysis
  of {RF} surface loss in a planar {2D} qubit}} (\bibinfo {year} {2025}),\
  \Eprint {https://arxiv.org/abs/2507.18672} {arXiv:2507.18672} \BibitemShut
  {NoStop}%
\bibitem [{\citenamefont {Wang}\ \emph {et~al.}(2026)\citenamefont {Wang},
  \citenamefont {Guan}, \citenamefont {Wu}, \citenamefont {Zhang},
  \citenamefont {Li}, \citenamefont {Chen}, \citenamefont {Wan}, \citenamefont
  {Xia},\ and\ \citenamefont {Zhao}}]{sesq2026}%
  \BibitemOpen
  \bibfield  {author} {\bibinfo {author} {\bibfnamefont {Z.}~\bibnamefont
  {Wang}}, \bibinfo {author} {\bibfnamefont {S.}~\bibnamefont {Guan}}, \bibinfo
  {author} {\bibfnamefont {F.}~\bibnamefont {Wu}}, \bibinfo {author}
  {\bibfnamefont {X.}~\bibnamefont {Zhang}}, \bibinfo {author} {\bibfnamefont
  {Q.}~\bibnamefont {Li}}, \bibinfo {author} {\bibfnamefont {J.}~\bibnamefont
  {Chen}}, \bibinfo {author} {\bibfnamefont {X.}~\bibnamefont {Wan}}, \bibinfo
  {author} {\bibfnamefont {T.}~\bibnamefont {Xia}},\ and\ \bibinfo {author}
  {\bibfnamefont {H.-H.}\ \bibnamefont {Zhao}},\ }\href@noop {} {\bibinfo
  {title} {{SesQ}: a surface electrostatic simulator for precise energy
  participation ratio simulation in superconducting qubits}} (\bibinfo {year}
  {2026}),\ \Eprint {https://arxiv.org/abs/2603.28524} {arXiv:2603.28524}
  \BibitemShut {NoStop}%
\bibitem [{\citenamefont {Gimbutas}\ \emph {et~al.}(2026)\citenamefont
  {Gimbutas}, \citenamefont {Syong}, \citenamefont {Nguyen}, \citenamefont
  {Taylor}, \citenamefont {Ullom}, \citenamefont {Alpert}, \citenamefont
  {Bennett},\ and\ \citenamefont {McRae}}]{nist2026}%
  \BibitemOpen
  \bibfield  {author} {\bibinfo {author} {\bibfnamefont {Z.}~\bibnamefont
  {Gimbutas}}, \bibinfo {author} {\bibfnamefont {W.-R.}\ \bibnamefont {Syong}},
  \bibinfo {author} {\bibfnamefont {N.}~\bibnamefont {Nguyen}}, \bibinfo
  {author} {\bibfnamefont {A.}~\bibnamefont {Taylor}}, \bibinfo {author}
  {\bibfnamefont {J.~N.}\ \bibnamefont {Ullom}}, \bibinfo {author}
  {\bibfnamefont {B.~K.}\ \bibnamefont {Alpert}}, \bibinfo {author}
  {\bibfnamefont {D.~A.}\ \bibnamefont {Bennett}},\ and\ \bibinfo {author}
  {\bibfnamefont {C.~R.~H.}\ \bibnamefont {McRae}},\ }\href@noop {} {\bibinfo
  {title} {Precise {2D} electric field density simulations for superconducting
  quantum devices}} (\bibinfo {year} {2026}),\ \Eprint
  {https://arxiv.org/abs/2607.26242} {arXiv:2607.26242} \BibitemShut {NoStop}%
\bibitem [{\citenamefont {Shanto}\ \emph {et~al.}(2024)\citenamefont {Shanto},
  \citenamefont {Kuo}, \citenamefont {Miyamoto}, \citenamefont {Zhang},
  \citenamefont {Maurya}, \citenamefont {Vlachos}, \citenamefont {Hecht},
  \citenamefont {Shum},\ and\ \citenamefont {Levenson-Falk}}]{squadds2024}%
  \BibitemOpen
  \bibfield  {author} {\bibinfo {author} {\bibfnamefont {S.}~\bibnamefont
  {Shanto}}, \bibinfo {author} {\bibfnamefont {A.}~\bibnamefont {Kuo}},
  \bibinfo {author} {\bibfnamefont {C.}~\bibnamefont {Miyamoto}}, \bibinfo
  {author} {\bibfnamefont {H.}~\bibnamefont {Zhang}}, \bibinfo {author}
  {\bibfnamefont {V.}~\bibnamefont {Maurya}}, \bibinfo {author} {\bibfnamefont
  {E.}~\bibnamefont {Vlachos}}, \bibinfo {author} {\bibfnamefont
  {M.}~\bibnamefont {Hecht}}, \bibinfo {author} {\bibfnamefont {C.~W.}\
  \bibnamefont {Shum}},\ and\ \bibinfo {author} {\bibfnamefont
  {E.}~\bibnamefont {Levenson-Falk}},\ }\bibfield  {title} {\bibinfo {title}
  {{SQuADDS}: a validated design database and simulation workflow for
  superconducting qubit design},\ }\href
  {https://doi.org/10.22331/q-2024-09-09-1465} {\bibfield  {journal} {\bibinfo
  {journal} {Quantum}\ }\textbf {\bibinfo {volume} {8}},\ \bibinfo {pages}
  {1465} (\bibinfo {year} {2024})},\ \Eprint {https://arxiv.org/abs/2312.13483}
  {arXiv:2312.13483} \BibitemShut {NoStop}%
\bibitem [{\citenamefont {Shanto}\ \emph {et~al.}(2026)\citenamefont {Shanto},
  \citenamefont {Das},\ and\ \citenamefont {Levenson-Falk}}]{qcap2026}%
  \BibitemOpen
  \bibfield  {author} {\bibinfo {author} {\bibfnamefont {S.~A.}\ \bibnamefont
  {Shanto}}, \bibinfo {author} {\bibfnamefont {S.}~\bibnamefont {Das}},\ and\
  \bibinfo {author} {\bibfnamefont {E.~M.}\ \bibnamefont {Levenson-Falk}},\
  }\href@noop {} {\bibinfo {title} {{QCap}: a physics-corrected graph neural
  network for the capacitance matrix of any planar superconducting device
  layout}} (\bibinfo {year} {2026}),\ \Eprint
  {https://arxiv.org/abs/2611.22057} {arXiv:2611.22057} \BibitemShut {NoStop}%
\bibitem [{\citenamefont {{Palace developers}}(2026)}]{palace}%
  \BibitemOpen
  \bibfield  {author} {\bibinfo {author} {\bibnamefont {{Palace developers}}},\
  }\href@noop {} {\bibinfo {title} {{Palace}: {3D} finite element solver for
  computational electromagnetics}},\ \bibinfo {howpublished}
  {\url{https://github.com/awslabs/palace}} (\bibinfo {year} {2026}),\ \bibinfo
  {note} {version 0.20.0}\BibitemShut {NoStop}%
\bibitem [{\citenamefont {Unger}(1957)}]{unger1957}%
  \BibitemOpen
  \bibfield  {author} {\bibinfo {author} {\bibfnamefont {H.~G.}\ \bibnamefont
  {Unger}},\ }\bibfield  {title} {\bibinfo {title} {Circular electric wave
  transmission in a dielectric-coated waveguide},\ }\href
  {https://doi.org/10.1002/j.1538-7305.1957.tb01507.x} {\bibfield  {journal}
  {\bibinfo  {journal} {Bell Syst. Tech. J.}\ }\textbf {\bibinfo {volume}
  {36}},\ \bibinfo {pages} {1253} (\bibinfo {year} {1957})}\BibitemShut
  {NoStop}%
\bibitem [{\citenamefont {Wheeler}(1942)}]{wheeler1942}%
  \BibitemOpen
  \bibfield  {author} {\bibinfo {author} {\bibfnamefont {H.~A.}\ \bibnamefont
  {Wheeler}},\ }\bibfield  {title} {\bibinfo {title} {Formulas for the skin
  effect},\ }\href {https://doi.org/10.1109/JRPROC.1942.232015} {\bibfield
  {journal} {\bibinfo  {journal} {Proc. IRE}\ }\textbf {\bibinfo {volume}
  {30}},\ \bibinfo {pages} {412} (\bibinfo {year} {1942})}\BibitemShut
  {NoStop}%
\bibitem [{\citenamefont {Irwin}(1957)}]{irwin1957}%
  \BibitemOpen
  \bibfield  {author} {\bibinfo {author} {\bibfnamefont {G.~R.}\ \bibnamefont
  {Irwin}},\ }\bibfield  {title} {\bibinfo {title} {Analysis of stresses and
  strains near the end of a crack traversing a plate},\ }\href
  {https://doi.org/10.1115/1.4011547} {\bibfield  {journal} {\bibinfo
  {journal} {J. Appl. Mech.}\ }\textbf {\bibinfo {volume} {24}},\ \bibinfo
  {pages} {361} (\bibinfo {year} {1957})}\BibitemShut {NoStop}%
\bibitem [{\citenamefont {Muratov}\ \emph {et~al.}(2022)\citenamefont
  {Muratov}, \citenamefont {Novaga},\ and\ \citenamefont
  {Ruffini}}]{muratov2022}%
  \BibitemOpen
  \bibfield  {author} {\bibinfo {author} {\bibfnamefont {C.~B.}\ \bibnamefont
  {Muratov}}, \bibinfo {author} {\bibfnamefont {M.}~\bibnamefont {Novaga}},\
  and\ \bibinfo {author} {\bibfnamefont {B.}~\bibnamefont {Ruffini}},\
  }\bibfield  {title} {\bibinfo {title} {Conducting flat drops in a confining
  potential},\ }\href {https://doi.org/10.1007/s00205-021-01738-0} {\bibfield
  {journal} {\bibinfo  {journal} {Arch. Ration. Mech. Anal.}\ }\textbf
  {\bibinfo {volume} {243}},\ \bibinfo {pages} {1773} (\bibinfo {year}
  {2022})},\ \Eprint {https://arxiv.org/abs/2006.02839} {arXiv:2006.02839}
  \BibitemShut {NoStop}%
\bibitem [{\citenamefont {Lewin}(1984)}]{lewin1984}%
  \BibitemOpen
  \bibfield  {author} {\bibinfo {author} {\bibfnamefont {L.}~\bibnamefont
  {Lewin}},\ }\bibfield  {title} {\bibinfo {title} {A method of avoiding the
  edge current divergence in perturbation loss calculations},\ }\href
  {https://doi.org/10.1109/TMTT.1984.1132762} {\bibfield  {journal} {\bibinfo
  {journal} {IEEE Trans. Microwave Theory Tech.}\ }\textbf {\bibinfo {volume}
  {32}},\ \bibinfo {pages} {717} (\bibinfo {year} {1984})}\BibitemShut
  {NoStop}%
\bibitem [{\citenamefont {Holloway}\ and\ \citenamefont
  {Kuester}(1994)}]{holloway1994}%
  \BibitemOpen
  \bibfield  {author} {\bibinfo {author} {\bibfnamefont {C.~L.}\ \bibnamefont
  {Holloway}}\ and\ \bibinfo {author} {\bibfnamefont {E.~F.}\ \bibnamefont
  {Kuester}},\ }\bibfield  {title} {\bibinfo {title} {Edge shape effects and
  quasi-closed form expressions for the conductor loss of microstrip lines},\
  }\href {https://doi.org/10.1029/93RS03062} {\bibfield  {journal} {\bibinfo
  {journal} {Radio Sci.}\ }\textbf {\bibinfo {volume} {29}},\ \bibinfo {pages}
  {539} (\bibinfo {year} {1994})}\BibitemShut {NoStop}%
\bibitem [{\citenamefont {Sch{\"o}berl}(1997)}]{schoberl1997}%
  \BibitemOpen
  \bibfield  {author} {\bibinfo {author} {\bibfnamefont {J.}~\bibnamefont
  {Sch{\"o}berl}},\ }\bibfield  {title} {\bibinfo {title} {{NETGEN}: an
  advancing front {2D/3D}-mesh generator based on abstract rules},\ }\href
  {https://doi.org/10.1007/s007910050004} {\bibfield  {journal} {\bibinfo
  {journal} {Comput. Visual. Sci.}\ }\textbf {\bibinfo {volume} {1}},\ \bibinfo
  {pages} {41} (\bibinfo {year} {1997})}\BibitemShut {NoStop}%
\bibitem [{\citenamefont {Acharya}\ \emph {et~al.}(2026)\citenamefont
  {Acharya}, \citenamefont {Perez~Lozano}, \citenamefont {Ivanov},
  \citenamefont {Massar}, \citenamefont {Vrancken}, \citenamefont {Canvel},
  \citenamefont {Li}, \citenamefont {Vadiraj}, \citenamefont {Van~Damme},
  \citenamefont {Aghaeimeibodi}, \citenamefont {Khalajhedayati}, \citenamefont
  {Mongillo}, \citenamefont {Painter}, \citenamefont {Wan}, \citenamefont
  {Poto{\v c}nik},\ and\ \citenamefont {De~Greve}}]{acharya2026}%
  \BibitemOpen
  \bibfield  {author} {\bibinfo {author} {\bibfnamefont {R.}~\bibnamefont
  {Acharya}}, \bibinfo {author} {\bibfnamefont {D.}~\bibnamefont
  {Perez~Lozano}}, \bibinfo {author} {\bibfnamefont {T.}~\bibnamefont
  {Ivanov}}, \bibinfo {author} {\bibfnamefont {S.}~\bibnamefont {Massar}},
  \bibinfo {author} {\bibfnamefont {C.}~\bibnamefont {Vrancken}}, \bibinfo
  {author} {\bibfnamefont {Y.}~\bibnamefont {Canvel}}, \bibinfo {author}
  {\bibfnamefont {Y.}~\bibnamefont {Li}}, \bibinfo {author} {\bibfnamefont
  {A.~M.}\ \bibnamefont {Vadiraj}}, \bibinfo {author} {\bibfnamefont
  {J.}~\bibnamefont {Van~Damme}}, \bibinfo {author} {\bibfnamefont
  {S.}~\bibnamefont {Aghaeimeibodi}}, \bibinfo {author} {\bibfnamefont
  {A.}~\bibnamefont {Khalajhedayati}}, \bibinfo {author} {\bibfnamefont
  {M.}~\bibnamefont {Mongillo}}, \bibinfo {author} {\bibfnamefont
  {O.}~\bibnamefont {Painter}}, \bibinfo {author} {\bibfnamefont
  {D.}~\bibnamefont {Wan}}, \bibinfo {author} {\bibfnamefont {A.}~\bibnamefont
  {Poto{\v c}nik}},\ and\ \bibinfo {author} {\bibfnamefont {K.}~\bibnamefont
  {De~Greve}},\ }\href@noop {} {\bibinfo {title} {Ultra-high {Q}-factor
  superconducting tantalum resonators on 300 mm {Si} wafers}} (\bibinfo {year}
  {2026}),\ \Eprint {https://arxiv.org/abs/2606.10719} {arXiv:2606.10719}
  \BibitemShut {NoStop}%
\bibitem [{\citenamefont {Geuzaine}\ and\ \citenamefont
  {Remacle}(2009)}]{geuzaine2009}%
  \BibitemOpen
  \bibfield  {author} {\bibinfo {author} {\bibfnamefont {C.}~\bibnamefont
  {Geuzaine}}\ and\ \bibinfo {author} {\bibfnamefont {J.-F.}\ \bibnamefont
  {Remacle}},\ }\bibfield  {title} {\bibinfo {title} {Gmsh: A 3-{D} finite
  element mesh generator with built-in pre- and post-processing facilities},\
  }\href {https://doi.org/10.1002/nme.2579} {\bibfield  {journal} {\bibinfo
  {journal} {Int. J. Numer. Methods Eng.}\ }\textbf {\bibinfo {volume} {79}},\
  \bibinfo {pages} {1309} (\bibinfo {year} {2009})}\BibitemShut {NoStop}%
\bibitem [{\citenamefont {Wenner}\ \emph {et~al.}(2011)\citenamefont {Wenner},
  \citenamefont {Barends}, \citenamefont {Bialczak}, \citenamefont {Chen},
  \citenamefont {Kelly}, \citenamefont {Lucero}, \citenamefont {Mariantoni},
  \citenamefont {Megrant}, \citenamefont {O'Malley}, \citenamefont {Sank},
  \citenamefont {Vainsencher}, \citenamefont {Wang}, \citenamefont {White},
  \citenamefont {Yin}, \citenamefont {Zhao}, \citenamefont {Cleland},\ and\
  \citenamefont {Martinis}}]{wenner2011}%
  \BibitemOpen
  \bibfield  {author} {\bibinfo {author} {\bibfnamefont {J.}~\bibnamefont
  {Wenner}}, \bibinfo {author} {\bibfnamefont {R.}~\bibnamefont {Barends}},
  \bibinfo {author} {\bibfnamefont {R.~C.}\ \bibnamefont {Bialczak}}, \bibinfo
  {author} {\bibfnamefont {Y.}~\bibnamefont {Chen}}, \bibinfo {author}
  {\bibfnamefont {J.}~\bibnamefont {Kelly}}, \bibinfo {author} {\bibfnamefont
  {E.}~\bibnamefont {Lucero}}, \bibinfo {author} {\bibfnamefont
  {M.}~\bibnamefont {Mariantoni}}, \bibinfo {author} {\bibfnamefont
  {A.}~\bibnamefont {Megrant}}, \bibinfo {author} {\bibfnamefont {P.~J.~J.}\
  \bibnamefont {O'Malley}}, \bibinfo {author} {\bibfnamefont {D.}~\bibnamefont
  {Sank}}, \bibinfo {author} {\bibfnamefont {A.}~\bibnamefont {Vainsencher}},
  \bibinfo {author} {\bibfnamefont {H.}~\bibnamefont {Wang}}, \bibinfo {author}
  {\bibfnamefont {T.~C.}\ \bibnamefont {White}}, \bibinfo {author}
  {\bibfnamefont {Y.}~\bibnamefont {Yin}}, \bibinfo {author} {\bibfnamefont
  {J.}~\bibnamefont {Zhao}}, \bibinfo {author} {\bibfnamefont {A.~N.}\
  \bibnamefont {Cleland}},\ and\ \bibinfo {author} {\bibfnamefont {J.~M.}\
  \bibnamefont {Martinis}},\ }\bibfield  {title} {\bibinfo {title} {Surface
  loss simulations of superconducting coplanar waveguide resonators},\ }\href
  {https://doi.org/10.1063/1.3637047} {\bibfield  {journal} {\bibinfo
  {journal} {Appl. Phys. Lett.}\ }\textbf {\bibinfo {volume} {99}},\ \bibinfo
  {pages} {113513} (\bibinfo {year} {2011})},\ \Eprint
  {https://arxiv.org/abs/1107.4698} {arXiv:1107.4698} \BibitemShut {NoStop}%
\bibitem [{\citenamefont {Lahtinen}\ and\ \citenamefont
  {M{\"o}tt{\"o}nen}(2020)}]{lahtinen2020}%
  \BibitemOpen
  \bibfield  {author} {\bibinfo {author} {\bibfnamefont {V.}~\bibnamefont
  {Lahtinen}}\ and\ \bibinfo {author} {\bibfnamefont {M.}~\bibnamefont
  {M{\"o}tt{\"o}nen}},\ }\bibfield  {title} {\bibinfo {title} {Effects of
  device geometry and material properties on dielectric losses in
  superconducting coplanar-waveguide resonators},\ }\href
  {https://doi.org/10.1088/1361-648X/ab98c8} {\bibfield  {journal} {\bibinfo
  {journal} {J. Phys.: Condens. Matter}\ }\textbf {\bibinfo {volume} {32}},\
  \bibinfo {pages} {405702} (\bibinfo {year} {2020})},\ \Eprint
  {https://arxiv.org/abs/2002.12801} {arXiv:2002.12801} \BibitemShut {NoStop}%
\bibitem [{\citenamefont {Minev}\ \emph {et~al.}(2021)\citenamefont {Minev},
  \citenamefont {Leghtas}, \citenamefont {Mundhada}, \citenamefont
  {Christakis}, \citenamefont {Pop},\ and\ \citenamefont
  {Devoret}}]{minev2021}%
  \BibitemOpen
  \bibfield  {author} {\bibinfo {author} {\bibfnamefont {Z.~K.}\ \bibnamefont
  {Minev}}, \bibinfo {author} {\bibfnamefont {Z.}~\bibnamefont {Leghtas}},
  \bibinfo {author} {\bibfnamefont {S.~O.}\ \bibnamefont {Mundhada}}, \bibinfo
  {author} {\bibfnamefont {L.}~\bibnamefont {Christakis}}, \bibinfo {author}
  {\bibfnamefont {I.~M.}\ \bibnamefont {Pop}},\ and\ \bibinfo {author}
  {\bibfnamefont {M.~H.}\ \bibnamefont {Devoret}},\ }\bibfield  {title}
  {\bibinfo {title} {Energy-participation quantization of {Josephson}
  circuits},\ }\href {https://doi.org/10.1038/s41534-021-00461-8} {\bibfield
  {journal} {\bibinfo  {journal} {npj Quantum Inf.}\ }\textbf {\bibinfo
  {volume} {7}},\ \bibinfo {pages} {131} (\bibinfo {year} {2021})},\ \Eprint
  {https://arxiv.org/abs/2010.00620} {arXiv:2010.00620} \BibitemShut {NoStop}%
\bibitem [{\citenamefont {Huang}(2021)}]{huang2021}%
  \BibitemOpen
  \bibfield  {author} {\bibinfo {author} {\bibfnamefont {F.}~\bibnamefont
  {Huang}},\ }\bibfield  {title} {\bibinfo {title} {Re-adjustments for {MOM}
  calculations of microstrip and stripline power dissipation},\ }\href
  {https://doi.org/10.1017/S1759078720000975} {\bibfield  {journal} {\bibinfo
  {journal} {Int. J. Microw. Wirel. Technol.}\ }\textbf {\bibinfo {volume}
  {13}},\ \bibinfo {pages} {255} (\bibinfo {year} {2021})},\ \bibinfo {note}
  {published online 30 July 2020}\BibitemShut {NoStop}%
\bibitem [{\citenamefont {Koch}\ \emph {et~al.}(2007)\citenamefont {Koch},
  \citenamefont {Yu}, \citenamefont {Gambetta}, \citenamefont {Houck},
  \citenamefont {Schuster}, \citenamefont {Majer}, \citenamefont {Blais},
  \citenamefont {Devoret}, \citenamefont {Girvin},\ and\ \citenamefont
  {Schoelkopf}}]{koch2007}%
  \BibitemOpen
  \bibfield  {author} {\bibinfo {author} {\bibfnamefont {J.}~\bibnamefont
  {Koch}}, \bibinfo {author} {\bibfnamefont {T.~M.}\ \bibnamefont {Yu}},
  \bibinfo {author} {\bibfnamefont {J.}~\bibnamefont {Gambetta}}, \bibinfo
  {author} {\bibfnamefont {A.~A.}\ \bibnamefont {Houck}}, \bibinfo {author}
  {\bibfnamefont {D.~I.}\ \bibnamefont {Schuster}}, \bibinfo {author}
  {\bibfnamefont {J.}~\bibnamefont {Majer}}, \bibinfo {author} {\bibfnamefont
  {A.}~\bibnamefont {Blais}}, \bibinfo {author} {\bibfnamefont {M.~H.}\
  \bibnamefont {Devoret}}, \bibinfo {author} {\bibfnamefont {S.~M.}\
  \bibnamefont {Girvin}},\ and\ \bibinfo {author} {\bibfnamefont {R.~J.}\
  \bibnamefont {Schoelkopf}},\ }\bibfield  {title} {\bibinfo {title}
  {Charge-insensitive qubit design derived from the {Cooper} pair box},\ }\href
  {https://doi.org/10.1103/PhysRevA.76.042319} {\bibfield  {journal} {\bibinfo
  {journal} {Phys. Rev. A}\ }\textbf {\bibinfo {volume} {76}},\ \bibinfo
  {pages} {042319} (\bibinfo {year} {2007})},\ \Eprint
  {https://arxiv.org/abs/cond-mat/0703002} {arXiv:cond-mat/0703002}
  \BibitemShut {NoStop}%
\bibitem [{\citenamefont {Gao}\ \emph {et~al.}(2006)\citenamefont {Gao},
  \citenamefont {Zmuidzinas}, \citenamefont {Mazin}, \citenamefont {Day},\ and\
  \citenamefont {Leduc}}]{gao2006}%
  \BibitemOpen
  \bibfield  {author} {\bibinfo {author} {\bibfnamefont {J.}~\bibnamefont
  {Gao}}, \bibinfo {author} {\bibfnamefont {J.}~\bibnamefont {Zmuidzinas}},
  \bibinfo {author} {\bibfnamefont {B.~A.}\ \bibnamefont {Mazin}}, \bibinfo
  {author} {\bibfnamefont {P.~K.}\ \bibnamefont {Day}},\ and\ \bibinfo {author}
  {\bibfnamefont {H.~G.}\ \bibnamefont {Leduc}},\ }\bibfield  {title} {\bibinfo
  {title} {Experimental study of the kinetic inductance fraction of
  superconducting coplanar waveguide},\ }\href
  {https://doi.org/10.1016/j.nima.2005.12.075} {\bibfield  {journal} {\bibinfo
  {journal} {Nucl. Instrum. Methods Phys. Res. A}\ }\textbf {\bibinfo {volume}
  {559}},\ \bibinfo {pages} {585} (\bibinfo {year} {2006})}\BibitemShut
  {NoStop}%
\bibitem [{\citenamefont {Li}\ \emph {et~al.}(2022)\citenamefont {Li},
  \citenamefont {Barry}, \citenamefont {Pan}, \citenamefont {Albert},
  \citenamefont {Cecil}, \citenamefont {Chang}, \citenamefont {Dibert},
  \citenamefont {Lisovenko},\ and\ \citenamefont {Yefremenko}}]{li2022}%
  \BibitemOpen
  \bibfield  {author} {\bibinfo {author} {\bibfnamefont {J.}~\bibnamefont
  {Li}}, \bibinfo {author} {\bibfnamefont {P.~S.}\ \bibnamefont {Barry}},
  \bibinfo {author} {\bibfnamefont {Z.}~\bibnamefont {Pan}}, \bibinfo {author}
  {\bibfnamefont {C.}~\bibnamefont {Albert}}, \bibinfo {author} {\bibfnamefont
  {T.}~\bibnamefont {Cecil}}, \bibinfo {author} {\bibfnamefont {C.~L.}\
  \bibnamefont {Chang}}, \bibinfo {author} {\bibfnamefont {K.}~\bibnamefont
  {Dibert}}, \bibinfo {author} {\bibfnamefont {M.}~\bibnamefont {Lisovenko}},\
  and\ \bibinfo {author} {\bibfnamefont {V.}~\bibnamefont {Yefremenko}},\
  }\href@noop {} {\bibinfo {title} {Strategies for reducing frequency scatter
  in large arrays of superconducting resonators}} (\bibinfo {year} {2022}),\
  \Eprint {https://arxiv.org/abs/2203.17244} {arXiv:2203.17244} \BibitemShut
  {NoStop}%
\bibitem [{\citenamefont {Smirnov}\ \emph {et~al.}(2024)\citenamefont
  {Smirnov}, \citenamefont {Krivko}, \citenamefont {Solovyova}, \citenamefont
  {Ivanov},\ and\ \citenamefont {Rodionov}}]{smirnov2024}%
  \BibitemOpen
  \bibfield  {author} {\bibinfo {author} {\bibfnamefont {N.~S.}\ \bibnamefont
  {Smirnov}}, \bibinfo {author} {\bibfnamefont {E.~A.}\ \bibnamefont {Krivko}},
  \bibinfo {author} {\bibfnamefont {A.~A.}\ \bibnamefont {Solovyova}}, \bibinfo
  {author} {\bibfnamefont {A.~I.}\ \bibnamefont {Ivanov}},\ and\ \bibinfo
  {author} {\bibfnamefont {I.~A.}\ \bibnamefont {Rodionov}},\ }\bibfield
  {title} {\bibinfo {title} {Wiring surface loss of a superconducting transmon
  qubit},\ }\href {https://doi.org/10.1038/s41598-024-57248-y} {\bibfield
  {journal} {\bibinfo  {journal} {Sci. Rep.}\ }\textbf {\bibinfo {volume}
  {14}},\ \bibinfo {pages} {7326} (\bibinfo {year} {2024})},\ \Eprint
  {https://arxiv.org/abs/2311.16794} {arXiv:2311.16794} \BibitemShut {NoStop}%
\bibitem [{\citenamefont {Yaker}\ and\ \citenamefont
  {Dirnegger}(2026)}]{capsurf2026}%
  \BibitemOpen
  \bibfield  {author} {\bibinfo {author} {\bibfnamefont {J.}~\bibnamefont
  {Yaker}}\ and\ \bibinfo {author} {\bibfnamefont {N.}~\bibnamefont
  {Dirnegger}},\ }\href {https://doi.org/10.5281/zenodo.25557635} {\bibinfo
  {title} {{CapSurf}: code and data for ``{S}urface participation of
  superconducting circuits from two capacitance calculations''}},\ \bibinfo
  {howpublished} {Zenodo} (\bibinfo {year} {2026}),\ \bibinfo {note} {version
  1.0.0}\BibitemShut {NoStop}%
\end{thebibliography}%

\end{document}